\documentclass[prd,nofootinbib,showkeys,preprintnumbers,12pt]{revtex4-2}

\usepackage[colorlinks,linkcolor=black,citecolor=black,hyperindex,CJKbookmarks=true]{hyperref}
\usepackage{amsbsy,amsfonts,amsmath,amssymb}
\usepackage{cleveref} 
\usepackage[g]{esvect} 
\usepackage{makecell}
\usepackage{float}
\usepackage{setspace}
\usepackage{extarrows}
\usepackage{array}

\crefname{equation}{}{}
\crefname{chapter}{Chapter}{Chapters}
\crefname{section}{Section}{Sections}
\crefname{subsection}{Subsection}{Subsections}
\crefname{subsubsection}{Subsubsection}{Subsubsections}
\crefname{figure}{Figure}{Figures}
\crefname{table}{Table}{Tables}
\crefname{appendix}{Appendix}{Appendices}

\allowdisplaybreaks

\begin{document}

\title{Analytical study on uncharged non-conformal relativistic fluid in an external electromagnetic field}

\author{Chao Wu} \email{chaowu@ahu.edu.cn} \author{Tingqing Zhou} \author{Zihao Wang}

\affiliation{School of Physics, Anhui University, Hefei 230601, China}

\begin{abstract}\normalsize
We propose a complete analytical model of electrically neutral and non-conformal relativistic fluid in general dimensions under the influence of an external electromagnetic field. The model is built within the framework of fluid/gravity correspondence and the bulk geometry is the dimensionally reduced compactified AdS black hole with a manually introduced probe vector field. We derive exact analytical results for all second order transport coefficients related to the external electromagnetic field. The results are presented for general dimensions and exhibit a novel analytical structure.
\end{abstract}


\preprint{\href{http://arxiv.org/abs/}{{\tt arXiv:}}}

\maketitle

\begin{minipage}[c]{0.94\textwidth}\setstretch{1.08}
\hrule \vspace{0.5em}
\tableofcontents
\vspace{0.5em} \hrule
\end{minipage}

\section{Introduction}

Relativistic hydrodynamics is a theory applicable to a wide range of scales and in many aspects of physics. Analytical studies in this field are important for the following reasons:
First, to solve the Navier-Stokes equation analytically is of mathematical interest in its own right, the existence and smoothness of the Navier-Stokes equation is one of the Millennium Prize Problems.
Second, the analytical results help us to obtain an intuitive understanding and find identities or symmetries.
Third, the analytical results are useful for developing numerical methods and testing the codes. These reasons strongly motivate us to continue deriving exact analytical results of the relativistic fluids \cite{Wu1508,Wu1604,Wu1807,Wu2012,Wu2111,Wu2307} via the fluid/gravity correspondence \cite{Bhattacharyya0712,Bhattacharyya0803}.

The heavy ion collisions and astrophysics are the two important application areas of relativistic hydrodynamics. A common feature in these two fields is that the relativistic fluids are often subject to external electromagnetic fields. One interesting observation is that, almost all holographic studies on the influence of an external electromagnetic field on relativistic fluids use 4-dimensional (4D) charged conformal fluids \cite{Banerjee0809,Erdmenger0809,Son0906,Amado1102,Landsteiner1107,Landsteiner1312,Megias1304,
Kalaydzhyan1102,Gahramanov1203,Hu1311}. There is, to our knowledge, only one exception that ref. \cite{Gynther1005} calculates the anomaly-induced conductivities for 4D neutral conformal fluids. The bulk geometries in refs. \cite{Banerjee0809,Erdmenger0809,Son0906,Amado1102,Landsteiner1107,Landsteiner1312,Megias1304,
Kalaydzhyan1102,Gahramanov1203,Hu1311} are typically the RN-AdS$_5$ black hole \cite{Banerjee0809,Erdmenger0809,Son0906,Amado1102,Landsteiner1107,Landsteiner1312,Megias1304,Gahramanov1203,Hu1311} and the 5D STU black hole \cite{Kalaydzhyan1102}, both in the planar limit.

Studies using the RN-AdS black hole have yielded many important results, such as the chiral vortical and chiral magnetic conductivities \cite{Son0906,Amado1102,Landsteiner1107,Landsteiner1312,Gahramanov1203,Megias1304}, and the second order transport coefficients \cite{Banerjee0809,Erdmenger0809,Megias1304}. A practical limitation is that the analytical forms of the second order transport coefficients derived for the RN-AdS black hole are too complicated to get a physical intuition. When an external electromagnetic field is included, it is even impossible to obtain exact analytical results for some second order coefficients in the stress tensor \cite{Megias1304}.

Motivated by the above issues, this work aims to investigate the transport properties of an uncharged, non-conformal relativistic fluid in an external electromagnetic field in general dimensions. This choice is motivated by the following considerations:
First, a neutral bulk geometry is simpler than a charged one, from which one can obtain exact analytical results simple enough to provide direct physical insight.
Second, with the background charge density set to zero, we consider a non-conformal bulk geometry to obtain a sufficiently rich set of transport coefficients for the dual fluid. In addition, we can also obtain transport coefficients for scalar viscous terms of the external electromagnetic field that have not been derived in previous studies.
Third, performing the calculations in arbitrary dimensions can help us find the pattern of the general form of the results. Moreover, components of the magnetic field depend on the number of spatial dimensions. Previous studies have rarely discussed the viscous terms of the magnetic field in spatial dimensions other than three. We therefore aim to construct such viscous terms involving the magnetic field in general dimensions.

To achieve our goal, we use the dimensionally reduced compactified AdS black hole with a probe U(1) gauge field that does not backreact on the geometry. The boundary value of the vector probe can be interpreted as an external electromagnetic field acting on the dual uncharged non-conformal relativistic fluid. Compared with our previous works \cite{Wu1508,Wu1604,Wu1807,Wu2012,Wu2111,Wu2307}, the new terms appearing in the stress-energy tensor are those related to the external electromagnetic field:
\begin{align}
T_{\mu\nu} \Big|_{\rm EM} = \lambda_E E_{\langle\mu} E_{\nu\rangle} + \lambda_B \left( - \tilde B_{\langle\mu}^{~~\rho} \tilde B_{\nu\rangle\rho} \right) + P_{\mu\nu} \left[ \xi_E E_\rho^2 + \xi_B \left( - \frac12 \tilde B_{\rho\sigma}^2 \right) \right].
\end{align}
Here $E_\mu$ and $\tilde B_{\mu\nu}$ are the electric field and the dual magnetic field, respectively, and the latter definition is valid for all spacetime dimensions $d\geq 3$.  $\lambda_E$ and $\lambda_B$ are the transport coefficients of the tensor terms involving the external electric and magnetic fields. Ref. \cite{Megias1304} has derived them for the 4D charged conformal relativistic fluid dual to the RN-AdS$_5$ black hole and it offers only series-expanded analytical expressions, not exact analytical results for these two coefficients. As far as we know, $\xi_E$ and $\xi_B$ have never been derived in the literature, they are present because the relativistic fluid is non-conformal.

The external electromagnetic field induces an electric current in the dual relativistic fluid:
\begin{align}
J_\mu =&\; \sigma_E E_\mu + \eta\tau_E P_\mu^\nu DE_\nu + \omega_B \frac{(-1)^{d-3}}{(d-3)!} \epsilon_{\mu\nu\rho\sigma_1\cdots\sigma_{d-3}} u^\rho \partial_{\bot}^\nu B^{\sigma_1\cdots\sigma_{d-3}} + \chi_1 \Omega_{\mu\nu} E^\nu \cr
&+ \chi_2 \sigma_{\mu\nu} E^\nu + \chi_3 E_\mu \partial u + \chi_5 (-1)^{d-3} \tilde B_{\mu\nu} Du^\nu.
\end{align}
Since the background geometry is charge-neutral and all the first and second order vector terms are defined transverse to $u^\mu$, the above satisfies $J_\mu u^\mu = 0$. There are six second order transport coefficients in the above: $\eta \tau_E$ is the relaxation time of the electric field, $\omega_B$ is connected with the vorticity of the magnetic field, and $\chi_{1,2,3,5}$ reflect the couplings between the external electromagnetic field and different hydrodynamic modes. To our knowledge, $\chi_3$ and $\chi_5$ have never been covered in previous studies.

In the following sections, we provide the definitions of all relevant viscous terms containing the external electromagnetic field and present details of the derivations for all second order transport coefficients.

\section{The reduced AdS black hole with probe vector field}

The action of the AdS black hole with the kinetic energy of a probe vector field $\mathcal A_{\hat M}$ reads
\begin{align}\label{eq: AdS(p+2) full action with probe vector}
S = &\; \frac1{2\kappa_{p+2}^2} \int d^{p+2}x \sqrt{-G} \left[\mathcal R+\frac{p(p+1)}{L^2} - \frac14 \mathcal F_{\hat M \hat N}^2 \right] - \frac{1}{\kappa_{p+2}^2} \int d^{p+1}x \sqrt{-H} \left[ \mathcal K + \frac{p}{L} \right].
\end{align}
The $(p+1)$-dimensional integral in the above contains the Gibbons-Hawking surface term and the counter term. The gravitational background is the usual AdS$_{p+2}$ black hole but with $q$ directions compactified, which can be written as \cite{Wu2111}
\begin{align}
ds^2 = \frac{r^2}{L^2} \left[ - f(r) dt^2 + \delta_{ij} dx^idx^j + \left( \frac{r}{L} \right)^{-4} \frac{dr^2}{f(r)} \right] + \frac{r^2}{L^2} \delta_{mn} dy^m dy^n,
\end{align}
in which $f(r) = 1 - \frac{r_H^{p+1}}{r^{p+1}}$ and the topological structure is $AdS_{p-q+2} \times \mathbf T^q$, with $\mathbf T^q$ is $q$-dimensional torus. The coordinates is set to be $x^{\hat M} = \{ x^M, \, y^m \}$ with $x^M = \{ x^\mu, \,r \}$ and $y^m$ are separately the coordinates of $AdS_{p-q+2} $ and $\mathbf T^q$.

Assuming the probe vector field $\mathcal A_{\hat M}$ depends only on $x^M$ and has no components on directions of $\mathbf T^q$, i.e. $\mathcal A_{\hat M} = \{ A_M(x^M), 0 \}$, so that $\mathcal A_M(x^M) = A_M(x^M)$ and $\mathcal A_m = 0$. The nontrivial components of the field strength $\mathcal F_{\hat M \hat N}$ are
\begin{align}
\mathcal F_{\hat M \hat N}(x^M) =
\begin{cases}
  \mathcal F_{MN} = \partial_M \mathcal A_N - \partial_N \mathcal A_M = \partial_M A_N - \partial_N A_M = F_{MN}(x^M) \cr
  \mathcal F_{Mn} = \partial_M \mathcal A_n - \partial_n \mathcal A_M = - \partial_n A_M = 0 \cr
  \mathcal F_{mn} = \partial_m \mathcal A_n - \partial_n \mathcal A_m = 0
\end{cases}
\end{align}
We use the reduction metric ansatz in \cite{Wu2111}
\begin{align}\label{eq: (p+2)D reduction ansatz}
ds^2 = e^{2\alpha_1 A} g_{MN} dx^M dx^N + e^{2\alpha_2 A} \delta_{mn} dy^m dy^n,
\end{align}
such that the kinetic term of probe vector in \cref{eq: AdS(p+2) full action with probe vector} is reduced to
\begin{align}
\mathcal F_{\hat M \hat N}^2 = G^{\hat M \hat P} G^{\hat N \hat Q} \mathcal F_{\hat M \hat N} F_{\hat P \hat Q} = e^{-4\alpha_1 A} g^{MP} g^{NQ} F_{MN} F_{PQ} = e^{-4\alpha_1 A} F_{MN}^2.
\end{align}
The dimensional reduction of the metric and dilaton terms can also be found in \cite{Wu2111}. After rescaling the scalar $A$ in \cref{eq: (p+2)D reduction ansatz}, one can finally get the $(p-q+2)$-dimensional reduced action with probe vector field $A_M$:
\begin{align}\label{eq: action rAdS BH in CR form}
S =&\, \frac1{2\kappa_{p-q+2}^2} \int d^{p-q+2}x \sqrt{-g} \left[ R - \frac12 (\partial \varphi)^2 - V(\varphi) - \frac14 e^{\gamma \varphi} F_{MN}^2 \right] \cr
& - \frac1{\kappa_{p-q+2}^2} \int d^{p-q+1}x \sqrt{-h} \, \left( K + \frac{p}{L} \, e^{- \frac{\gamma}{2} \varphi} \right) + S_{\rm c.t.}^{\rm EM}, \cr
V(\varphi) =& - \frac{p(p+1)}{L^2} e^{- \gamma \varphi}, \qquad\qquad \gamma^2 = \frac{2q}{p(p-q)}.
\end{align}
Note that in the bulk action, the dilaton $\varphi$ is coupled to the kinetic energy of the vector probe. We introduce the counter term of the external field $S_{\rm EM}^{\rm c.t.}$ by hand in the above, its explicit form is not necessary here, we can extract the counter term of the stress tensor directly from its divergent part, which will be given in \cref{sec: T and J}.

The equations of motion (EOMs) for the metric tensor, dilaton and vector probe are
\begin{align}
  & E_{MN} - T_{MN} = 0, \label{eq: Einstein equation} \\
  & \nabla^2 \varphi - V'(\varphi) - \frac{\gamma}4 e^{\gamma \varphi} F_{MN}^2 = 0, \label{eq: EOM varphi}  \\
  & \partial_N \left( \sqrt{-g} e^{\gamma\varphi} F^{MN} \right) = 0, \label{eq: EOM A}
\end{align}
in which $E_{MN} = R_{MN} - \frac12 g_{MN}R$ is the Einstein tensor and
\begin{align}\label{eq: bulk energy-momentum tensor}
  T_{MN} = \frac12 \Big(\partial_M \varphi \partial_N \varphi - \frac12 g_{MN} (\partial \varphi)^2\Big) - \frac12 g_{MN} V(\varphi) + \frac12 e^{\gamma\varphi} \left( F_{MP} F_N^{~P} - \frac14 g_{MN} F_{PQ}^2 \right)
\end{align}
is the bulk energy-momentum tensor.

The classical solutions of the EOMs are
\begin{align}\label{eq: the vacuum solution}
ds^2 = \left( \frac r{L} \right)^{\frac{2p}{p-q}} \left[ - f(r) dt^2 + \delta_{ij} dx^idx^j + \left( \frac{r}{L} \right)^{-4} \frac{dr^2}{f(r)} \right], \quad  e^\varphi = \left( \frac{r}{L} \right)^{p \gamma}, \quad A_M = 0.
\end{align}
Here the solution of $A_M$ must be 0, it can not be a constant vector as in \cite{Wu2412} where the solution of probe scalar can take a constant. The reason is that a constant vector violates the isotropy of the vacuum thus will change the background.

In the spirit of the fluid/gravity correspondence, the metric in \cref{eq: the vacuum solution} should be turned into the global on-shell form
\begin{align}\label{eq: global on-shell metric rAdS}
ds^2 =&\; r^\frac{2p}{p-q} \bigg[ - \Big( f(r_H(x),r) + k(r_H(x), u^\alpha(x), r) \Big) u_\mu(x) u_\nu(x) dx^\mu dx^\nu \cr
& - 2 P_\mu^\rho(u^\alpha(x)) w_\rho(u^\alpha(x), r) u_\nu(x) dx^\mu dx^\nu  \cr
& + \Big( P_{\mu\nu}(u^\alpha(x)) + \alpha _{\mu\nu}(r_H(x), u^\alpha(x), r) + h(r_H(x), u^\alpha(x), r) P_{\mu\nu}(u^\sigma(x)) \Big) dx^\mu dx^\nu \cr
& - 2 r^{-2} \Big( 1 + j(r_H(x), u^\alpha(x), r) \Big) u_\mu(x) dx^\mu dr \bigg].
\end{align}
All the definitions and conventions can be found in the author's previous works. The global on-shell probe vector field is defined as
\begin{align}
A_M(x^M) =
\begin{cases}
A_\mu(x^\mu,r) = e_\mu(x) + b(x,r) u_\mu(x) + P_\mu^\nu(x) a_\nu(x,r) \cr
A_r(x^\mu,r) = 0
\end{cases}
\end{align}
In the above, $e_\mu$ is the boundary value of $A_\mu$ and it is the vector potential of the external electromagnetic field for the relativistic fluid on the boundary. $b$ and $a_\mu$ are the perturbations of the temporal and spatial components of the probe vector. $A_r=0$ can be seen as a gauge inherited from previous studies on charged AdS$_5$ black hole \cite{Banerjee0809,Erdmenger0809} in the framework of fluid/gravity correspondence.

\section{The first order results}

The first order expanded form of the global on-shell metric for the reduced AdS black hole can be found in \cite{Wu2111,Wu2412}. To solve the metric perturbations in \cref{eq: global on-shell metric rAdS}, one needs to expand it to the first derivative order and put it into \cref{eq: Einstein equation,eq: EOM varphi}. Since the terms of vector probe in the bulk energy-momentum tensor \cref{eq: bulk energy-momentum tensor} is second order, all the first order perturbations in the metric will not be affected by the vector probe. What needs to be done in the first order is just solving the perturbations in the vector probe.

The first-order expansion of the external field is $e_\mu(x) = \delta e_\mu(0)$ with $\delta=x^\nu \partial_\nu$. This means $e_\mu(0) = 0$ in order not to violate the Lorentzian symmetry on the boundary. Then the probe vector can be expanded to the first order as
\begin{align}
A_0(x,r) = \delta e_0(0) - b^{(1)}(r), \qquad A_i(x,r) = \delta e_i(0) + a^{(1)}_i(r)
\end{align}
Put the first order expanded $A_0$ into \cref{eq: EOM A} one obtains
\begin{align}
\partial_r (r^p b_{(1)}') = 0.
\end{align}
The solution is
\begin{align}
b^{(1)}(r) = \frac{C}{r^{p-1}},
\end{align}
which gives $b^{(1)}=0$ if one sets the integral constant $C=0$.

We can get the differential equation for $a^{(1)}_i(r)$ in the same way:
\begin{align}
\partial_r \left( r^p f(r) \partial_r a^{(1)}_i \right) = (p-2) r^{p-3} L^2 E_i
\end{align}
The solution of which is written as $a^{(1)}_i(r) = F_a(r) E_i$, with
\begin{align}\label{eq: Fa solution}
F_a(r) = - \frac{L^2}{r} F\left( 1, \frac1{p+1}, \frac{p+2}{p+1}, \left( \frac{r_H}{r} \right)^{p+1} \right) + \frac{L^2 r_H^{p-2}}{(p-1)r^{p-1}} F\left( 1, \frac{p-1}{p+1}, \frac{2p}{p+1}, \left( \frac{r_H}{r} \right)^{p+1} \right)
\end{align}
The lowest order expansion of the above is
\begin{align}\label{eq: Fa expansion}
F_a(r) \simeq - \frac{L^2}{r} + \frac{L^2 r_H^{p-2}}{(p-1) r^{p-1}}.
\end{align}
The covariant form of the vector probe with the solved first-order perturbations is
\begin{align}\label{eq: 1st order covariant probe vector}
A_\mu(x^\mu,r) = e_\mu(x) + b(x,r) u_\mu(x) + P_\mu^\nu(x) F_a\left( \frac{r_H(x)}{r} \right) E_\nu(x).
\end{align}

The electric current can be calculated through the following holographic definition as in \cite{Wu1608}
\begin{align}\label{eq: definition of Jmu}
J_\mu^{(1)} = \frac1{2\kappa_{p-q+2}^2} \lim_{r \to \infty} \frac{(p-1)r^{p-1}}{L^{p-1}} \left( A_\mu^{(1)} + \frac{L^2}{r} E_\mu \right)
\end{align}
$\frac{L^2}{r} E_\mu$ in the above is the counter term which cancels the divergence brought by $-L^2/r$ in \cref{eq: Fa expansion}. Thus the covariant form of the first-order electric current is
\begin{align}
J_\mu^{(1)} = \frac1{2\kappa_{p-q+2}^2} \frac{r_H^{p-2}}{L^{p-3}} E_\mu,
\end{align}
from which one can extract the electrical conductivity as
\begin{align}
\sigma_E = \frac1{2\kappa_{p-q+2}^2} \frac{r_H^{p-2}}{L^{p-3}}.
\end{align}
The power of $r_H$ is the same as the charged AdS$_5$ black hole \cite{Hu1311,Megias1304} when $p=3$.

As we have explained in the beginning of this section that the vector probe does not affect the first order metric perturbations, thus the consequent stress tensor on the boundary will be the same as the case without the probe vector field as \cite{Wu2111}.

\section{Viscous terms of the external electromagnetic field in general dimensions}

\subsection{The expansion of the external electromagnetic field}

The bulk geometry is $(p-q+2)$-dimensional, so the dimension of relativistic fluid on the boundary is $d=p-q+1$, and the spatial dimension of the boundary fluid is $d-1 = p-q$.

At the second order, the external field should be expanded in the following form:
\begin{align}
e_\mu(x) = \delta e_\mu(0) + \frac{1}{2} \delta^2 e_\mu(0).
\end{align}
Sometimes we will denote $\delta e_\mu(0)$ briefly as $\delta e_\mu$, and the other quantities such as $F_{\mu\nu}$, $E_\mu$ and $\tilde B_{\mu\nu}$ will be treated similarly. Then the field strength is expanded as
\begin{align}\label{eq: F expansion}
F_{\mu\nu}(x) &= \partial_\mu e_\nu(x) - \partial_\nu e_\mu(x) = \partial_\mu \left( \delta e_\nu(0) + \frac{1}{2} \delta^2 e_\nu(0) \right) - \partial_\nu \left( \delta e_\mu(0) + \frac{1}{2} \delta^2 e_\mu(0) \right) \cr
&= \partial_\mu e_\nu(0) - \partial_\nu e_\mu(0) + \delta (\partial_\mu e_\nu(0) - \partial_\nu e_\mu(0)) = F_{\mu\nu}(0) + \delta F_{\mu\nu}(0).
\end{align}

The covariant form of the external electric field is the longitudinal part of $F_{\mu\nu}$: $E_\mu(x) = F_{\mu\nu}(x) u^\nu(x)$, its components are expanded as
\begin{align}\label{eq: E expansion}
E_0(x) &= F_{0i}(x) u^i(x) = (F_{0i}(0) + \delta F_{0i}(0)) \left( \delta \beta_i + \frac{1}{2} \delta^2 \beta_i \right) = F_{0i}(0) \delta \beta_i = -E_i(0) \delta \beta_i, \cr
E_i(x) &= F_{i0}(x) u^0(x) + F_{ij}(x) u^j(x) \cr
&= (F_{i0}(0) + \delta F_{i0}(0)) \left( 1 + \frac{1}{2} \delta \beta_j^2 \right) + (F_{ij}(0) + \delta F_{ij}(0)) \left( \delta \beta_j + \frac12 \delta^2 \beta_j \right) \cr
&= F_{i0}(0) + \delta F_{i0}(0) + F_{ij}(0) \delta \beta_j = E_i(0) + \delta E_i(0) + F_{ij}(0) \delta \beta_j.
\end{align}
Here it is defined $E_i(0) = F_{i0}(0) = \partial_i e_0(0) - \partial_0 e_i(0)$, the electric field exists for all dimensions $d\geq 2$.

The magnetic field exists in dimensions $d \geq 3$, it is defined as
\begin{align}\label{eq: def of B}
B_{\mu_1 \cdots \mu_{d-3}}(x) = \frac12 \epsilon_{\mu_1 \cdots \mu_{d-3} \nu\rho\sigma} u^\nu(x) F^{\rho\sigma}(x),
\end{align}
which gives
\begin{align}
B(x) = \frac12 \epsilon_{\nu\rho\sigma} u^\nu(x) F^{\rho\sigma}(x), \qquad B_\mu(x) = \frac12 \epsilon_{\mu\nu\rho\sigma} u^\nu(x) F^{\rho\sigma}(x)
\end{align}
in $d=3$ and $d=4$ as the usual definitions, respectively. The number of components of $B_{\mu_1 \cdots \mu_{d-3}}$ can be written as the combinatorial number $\binom{d-1}{d-3}$, since the magnetic field only has spatial components. Note $B_{\mu_1 \cdots \mu_{d-3}}$ is equal to its Hodge dual
\begin{align}\label{eq: def of tilde B}
\tilde B_{\mu\nu} = \frac1{(d-3)!} \epsilon_{\mu\nu\rho \sigma_1 \cdots \sigma_{d-3}} u^\rho B^{\sigma_1 \cdots \sigma_{d-3}},
\end{align}
because the number of components of $\tilde B_{\mu\nu}$ is $\binom{d-1}{2} = \binom{d-1}{d-3} = \frac{(d-1)!}{2! (d-3)!}$. One may wonder $\tilde B_{\mu\nu}$ should be connected with $F_{\mu\nu}$. Actually, $P^{\mu\nu}$ and $- u^\mu u^\nu$ can be seen as two projection tensors that project a vector on directions transverse and along $u^\mu$, so that $F_{\mu\nu}$ can be decomposed into the following parts
\begin{align}
F_{\mu\nu} &= P_\mu^\rho P_\nu^\sigma F_{\rho\sigma} + P_\mu^\rho (-u_\nu u^\sigma) F_{\rho\sigma} + (- u_\mu u^\rho) P_\nu^\sigma F_{\rho\sigma} + (- u_\mu u^\rho) (-u_\nu u^\sigma) F_{\rho\sigma} \cr
&= \tilde B_{\mu\nu} - u_\nu E_\mu + u_\mu E_\nu.
\end{align}
Then $\tilde B_{\mu\nu} = F_{\mu\nu} - u_\mu E_\nu + u_\nu E_\mu$, but the exact relation should be
\begin{align}
\tilde B_{\mu\nu} = (-1)^{d-3} (F_{\mu\nu} - u_\mu E_\nu + u_\nu E_\mu),
\end{align}
which can be shown by
\begin{align}
\tilde B_{\mu\nu} &= \frac1{(d-3)!} \epsilon_{\mu\nu\rho \sigma_1 \cdots \sigma_{d-3}} u^\rho B^{\sigma_1 \cdots \sigma_{d-3}} = \frac1{(d-3)!} \epsilon_{\mu\nu\rho \sigma_1 \cdots \sigma_{d-3}} u^\rho \frac12 \epsilon^{\sigma_1 \cdots \sigma_{d-3} \alpha \beta \gamma} u_\alpha F_{\beta \gamma} \cr
&= \frac{(-1)^{3(d-3)}}{2 (d-3)!} \epsilon_{\sigma_1 \cdots \sigma_{d-3} \mu\nu\rho} \epsilon^{\sigma_1 \cdots \sigma_{d-3} \alpha \beta \gamma} u^\rho u_\alpha F_{\beta \gamma} \cr
&= \frac{(-1)^{3(d-3)}}{2 (d-3)!} (-1) (d-3)! \delta_{\mu\nu\rho}^{\alpha \beta \gamma} u^\rho u_\alpha F_{\beta \gamma} =
\frac{- (-1)^{d-3}}{2}
\begin{vmatrix}
  \delta_\mu^\alpha & \delta_\nu^\alpha & \delta_\rho^\alpha \\
  \delta_\mu^\beta & \delta_\nu^\beta & \delta_\rho^\beta \\
  \delta_\mu^\gamma & \delta_\nu^\gamma & \delta_\rho^\gamma
\end{vmatrix} u^\rho u_\alpha F_{\beta \gamma} \cr
&= \frac{- (-1)^{d-3}}{2} \left( \delta_\mu^\alpha \delta^{\beta \gamma}_{\nu\rho} - \delta_\nu^\alpha \delta^{\beta\gamma}_{\mu\rho} + \delta_\rho^\alpha \delta^{\beta\gamma}_{\mu\nu} \right) u^\rho u_\alpha F_{\beta \gamma} \cr
&= (-1)^{d-3} (F_{\mu\nu} - u_\mu E_\nu + u_\nu E_\mu).
\end{align}
Notice that $(-1)^{2(d-3)} = 1$ since $2(d-3)$ is always even. The dual magnetic field $\tilde B_{\mu\nu}$ can describe the magnetic field in all spacetime dimensions that $d\geq 3$.

With \cref{eq: F expansion,eq: E expansion}, one can expand the dual magnetic field as
\begin{align}
\tilde B_{0i}(x) &= (-1)^{d-3} F_{ij}(0) \delta \beta_j, \cr
\tilde B_{ij}(x) &= (-1)^{d-3} \left( F_{ij}(0) + \delta F_{ij}(0) - \delta \beta_i E_j(0) + \delta \beta_j E_i(0) \right).
\end{align}
Thus
\begin{align}
\tilde B_{ij}(0) = (-1)^{d-3} F_{ij}(0), \quad \partial_\mu \tilde B_{ij}(x) = (-1)^{d-3} \left( \partial_\mu F_{ij}(0) - \partial_\mu \beta_i E_j(0) + \partial_\mu \beta_j E_i(0) \right).
\end{align}

\subsection{Definitions of all second-order viscous terms}

In this subsection, we will introduce all the viscous terms that are constructed from the external electromagnetic field.

The first part is the viscous scalars. The linear viscous scalar is defined as
\begin{align}
\mathbf s^{\rm e} = \partial^\mu_{\bot} E_\mu - (-1)^{d-3} \tilde B_{\mu\nu} \Omega^{\mu\nu} \to \partial_i E_i
\end{align}
Here $\to$ means the spatial component of the above viscous scalar. The transversal partial derivative is defined as $\partial_{\bot}^\mu = P^\mu_\nu \partial^\nu$, its derivative expansion can be written as
\begin{align}
\partial_{\bot}^0 = \delta \beta_i \partial_i, \qquad \partial_{\bot}^i = \delta \beta_i \partial_0 + \partial_i.
\end{align}
The first and second terms in the definition of $\mathbf s^{\rm e}$ are expanded as
\begin{align}
\partial^\mu_{\bot} E_\mu =&\; \partial_{\bot}^0 E_0 + \partial_{\bot}^i E_i = (\delta \beta_j \partial_j) ( - E_i \delta \beta_i) + (\delta \beta_i \partial_0 + \partial_i) \left( E_i + \delta E_i + F_{ij} \delta \beta_j \right) \cr
=&\; \partial_i E_i + F_{ij} \partial_i \beta_j,
\end{align}
and
\begin{align}
(-1)^{d-3} \tilde B_{\mu\nu} \Omega^{\mu\nu} &= 2 (-1)^{d-3} \tilde B_{0i}(x) \Omega_{0i}(x) + (-1)^{d-3} \tilde B_{ij}(x) \Omega_{ij}(x) \cr
&= 2 \Big( F_{ij}(0) \delta \beta_j \Big) \Big( \Omega_{ik}(0) \delta \beta_k \Big) + F_{ij}(0) \Omega_{ij}(0) = F_{ij}(0) \partial_i \beta_j.
\end{align}
Here we have used the expansion of the vortical tensor $\Omega_{\mu\nu} = P_\mu^\rho P_\nu^\lambda \nabla_{[\rho}u_{\lambda]}$:
\begin{align}
\Omega_{0i}(x) = \Omega_{ij}(0) \delta \beta_j, \qquad \Omega_{ij}(x) = \Omega_{ij}(0) + \delta\Omega_{ij}(0) + \delta \beta_{[i} \partial_{|0|} \beta_{j]}.
\end{align}
Thus the spatial component of $\mathbf s^{\rm e}$ is
\begin{align}
\partial^\mu_{\bot} E_\mu - (-1)^{d-3} \Omega^{\mu\nu} \tilde B_{\mu\nu} \to \partial_i E_i + F_{ik} \partial_i \beta_k - F_{ij} \partial_i \beta_j = \partial_i E_i.
\end{align}

The first three nonlinear scalar viscous terms are defined as
\begin{align}
\mathfrak S^{\rm e}_1 &= E_\mu^2 \to E_i^2, \qquad\qquad \mathfrak S^{\rm e}_2 = E_\mu Du^\mu \to E_i \partial_0 \beta_i, \cr
\mathfrak S^{\rm e}_3 &= \frac1{(d-3)!} B_{\mu_1 \cdots \mu_{d-3}}^2 = \frac12 \tilde B_{\mu\nu}^2 \to \frac12 \tilde B_{ij}^2 = \frac1{(d-3)!} B_{i_1\cdots i_{d-3}}^2.
\end{align}
The last one is just the second term in the covariant form of $\mathbf s^{\rm e}$:
\begin{align}
\mathfrak S^{\rm e}_4 = \frac{(-1)^{d-3}}{(d-3)!} \epsilon_{\mu\nu\rho\sigma_1\cdots \sigma_{d-3}} \Omega^{\mu\nu} u^\rho B^{\sigma_1\cdots \sigma_{d-3}} = (-1)^{d-3} \tilde B_{\mu\nu} \Omega^{\mu\nu} \to (-1)^{d-3} \tilde B_{ij} \Omega_{ij}
\end{align}
The special cases for $d=3,\ 4$ are separately
\begin{align}
\mathfrak S^{\rm e}_4 = \epsilon_{\mu\nu\rho} \Omega^{\mu\nu} u^\rho B \to \epsilon_{ij} \Omega_{ij} B, \qquad \mathfrak S^{\rm e}_4 = - \epsilon_{\mu\nu\rho\sigma} \Omega^{\mu\nu} u^\rho B^\sigma \to - \epsilon_{ijk} \Omega_{ij} B_k.
\end{align}

The vector part contains seven viscous terms. The most complicated ones are still the linear terms.

The first linear term is defined as:
\begin{align}
\mathbf v^{\rm e}_{1\mu} &= P_\mu^\nu DE_\nu - \frac{(-1)^{d-3}}{(d-3)!} \epsilon_{\mu\nu\rho\sigma_1\cdots\sigma_{d-3}} Du^\nu u^\rho B^{\sigma_1\cdots\sigma_{d-3}} = P_\mu^\nu DE_\nu - (-1)^{d-3} \tilde B_{\mu\nu} Du^\nu \cr
&\to \partial_0 E_i.
\end{align}
With the expansion of the temporal derivative  $D = u^\mu \partial_\mu = \partial_0 + \delta \beta_i \partial_i$, one has $Du^0 = \delta \beta_i \partial_0 \beta_i$ and $Du^i = \partial_0 \beta_i + \delta \partial_0 \beta_i$, and the temporal component is expanded as
\begin{align}
(\mathbf v^{\rm e}_1)_0 =&\; P_0^0 DE_0 + P_0^i DE_i - (-1)^{d-3} \tilde B_{0i} Du^i \cr
=&\; (- \delta \beta_i^2) (\partial_0 + \delta \beta_i \partial_i) (- E_i(0) \delta \beta_i) + (- \delta \beta_i) (\partial_0 + \delta \beta_i \partial_i) (E_i(0) + \delta E_i + F_{ij} \delta \beta_j) \cr
&\; - (-1)^{d-3} \big( (-1)^{d-3} F_{ij} \delta \beta_j \big) (\partial_0 \beta_i + \delta \partial_0 \beta_i) = 0 + \mathcal O(\partial^3).
\end{align}
Thus the 0-component of $\mathbf v^{\rm e}_{1\mu}$ has no terms at the second order. The spatial component of $\mathbf v^{\rm e}_{1\mu}$ can be expanded as
\begin{align}
\mathbf v^{\rm e}_{1i} =&\; P_i^0 DE_0 + P_i^j DE_j - (-1)^{d-3} \tilde B_{i0} Du^0 - (-1)^{d-3} \tilde B_{ij} Du^j \cr
=&\; \delta \beta_i (\partial_0 + \delta \beta_i \partial_i) (- E_i(0) \delta \beta_i) + (\delta_{ij} + \delta \beta_i \delta \beta_j) (\partial_0 + \delta \beta_i \partial_i) (E_j(0) + \delta E_j + F_{jk} \delta \beta_k)  \cr
&- (-1)^{d-3} \left[ - (-1)^{d-3} F_{ij} \delta \beta_j \right] \delta \beta_i \partial_0 \beta_i \cr
&- (-1)^{d-3} (-1)^{d-3} (F_{ij} + \delta F_{ij} - \delta \beta_i E_j + \delta \beta_j E_i) (\partial_0 \beta_j + \delta \partial_0 \beta_j) \cr
=&\; \partial_0 E_i + F_{ij} \delta \beta_j - F_{ij} \delta \beta_j = \partial_0 E_i.
\end{align}
From its spatial component, one can see that $\mathbf v^{\rm e}_{1\mu}$ characterizes the variation of the electric field with respect to time, the transport coefficient of this term is a relaxation time denoted as $\eta \tau_E$.

The other linear term in the vector part is the most complicated one that is defined as
\begin{align}
\mathbf v^{\rm e}_{2\mu} = \frac{(-1)^{d-3}}{(d-3)!} \epsilon_{\mu\nu\rho\sigma_1\cdots\sigma_{d-3}} u^\rho \partial_{\bot}^\nu B^{\sigma_1\cdots\sigma_{d-3}} - \Omega_{\mu\nu} E^\nu + \sigma_{\mu\nu} E^\nu - \frac{d-2}{d-1} E_\mu \partial u \to \partial_j F_{ij}.
\end{align}
The definition of the shear viscous tensor $\sigma_{\mu\nu}$ can be found in our previous works. Note that the first term in the right-hand side of the above does not equal $(-1)^{d-3} \partial_{\bot}^\nu \tilde B_{\mu\nu}$, because $u^\rho$ can not be exchanged with $\partial_{\bot}^\nu$. The temporal component does not have second order after expansion:
\begin{align}\label{eq: v^e_2 mu}
(\mathbf v^{\rm e}_2)_0 =&\; \frac{(-1)^{d-3}}{(d-3)!} \epsilon_{0ij k_1\cdots k_{d-3}} u^j \partial_{\bot}^i B^{k_1\cdots k_{d-3}} - \Omega_{0i} E_i + \sigma_{0i} E_i - \frac{d-2}{d-1} E_0 \partial u \cr
=&\; (-1)^{d-3} \delta \beta_j \partial_i \left[ \frac1{(d-3)!} \epsilon_{ij k_1\cdots k_{d-3}} B_{k_1\cdots k_{d-3}} \right] = (-1)^{d-3} \delta \beta_j \partial_i \tilde B_{ij} = 0 + \mathcal O(\partial^3).
\end{align}
Note the lowest orders of $\Omega_{0i}$, $\sigma_{0i}$ and $E_0$ are all the second, so the last three terms do not contribute to the second order. The spatial component after expansion gives
\begin{align}
\mathbf v^{\rm e}_{2i} &= \frac{(-1)^{d-3}}{(d-3)!} \epsilon_{ij0 k_1\cdots k_{d-3}} u^0 \partial_{\bot}^j B_{k_1\cdots k_{d-3}} - \Omega_{ij} E_j + \sigma_{ij} E_j - \frac{d-2}{d-1} E_i \partial u \cr
&= (-1)^{d-3} \partial_j \left[ \frac1{(d-3)!} \epsilon_{ij k_1\cdots k_{d-3}} B_{k_1\cdots k_{d-3}} \right] - \Omega_{ij} E_j + \sigma_{ij} E_j - \frac{d-2}{d-1} E_i \partial \beta \cr
&= (-1)^{d-3} \partial_j \tilde B_{ij} + \left( \sigma_{ij} - \Omega_{ij} - \frac{d-2}{d-1} E_i \partial \beta \right) E_j \cr
&= \partial_j F_{ij} - E_j \partial_j \beta_i + E_i \partial \beta + (\partial_j \beta_i - \delta_{ij} \partial \beta) E_j = \partial_j F_{ij}.
\end{align}
The above derivation shows that although the first term in \cref{eq: v^e_2 mu} does not equal $(-1)^{d-3} \partial_{\bot}^\nu \tilde B_{\mu\nu}$, its spatial component gives $(-1)^{d-3} \partial_j \tilde B_{ij}$. When $d=4$, $(-1)^{d-3} \partial_j \tilde B_{ij} = - \epsilon_{ijk} \partial_j B_k$, thus $\mathbf v^{\rm e}_{2\mu}$ relates to the vorticity of the magnetic field. We denote its transport coefficient $\omega_B$.

As for the nonlinear vector viscous terms, the first three are quite easy, their definitions and spatial components are
\begin{align}
\mathfrak V^{\rm e}_{1\mu} = \Omega_{\mu\nu} E^\nu \to \Omega_{ij} E_j, \qquad \mathfrak V^{\rm e}_{2\mu} = \sigma_{\mu\nu} E^\nu \to \sigma_{ij} E_j, \qquad \mathfrak V^{\rm e}_{3\mu} = E_\mu \partial u \to E_i \partial \beta.
\end{align}
The fourth viscous term is
\begin{align}
\mathfrak V^{\rm e}_{4\mu} = \frac{(-1)^{d-3}}{(d-3)!} \epsilon_{\mu\nu\rho\sigma_1\cdots\sigma_{d-3}} E^\nu u^\rho B^{\sigma_1\cdots\sigma_{d-3}} = (-1)^{d-3} \tilde B_{\mu\nu} E^\nu \to (-1)^{d-3} \tilde B_{ij} E_j.
\end{align}
The spatial component becomes $\epsilon_{ij} E_j B$ and $- \epsilon_{ijk} E_j B_k$ separately when $d=3$ and 4. The components of the fourth term are expanded as
\begin{align}
(\mathfrak V^{\rm e}_4)_0 &= (-1)^{d-3} \tilde B_{0i} E_i = F_{ij} \delta \beta_j (E_i + \delta E_i + F_{ij} \delta \beta_j) = 0 + \mathcal O(\partial^3), \cr
\mathfrak V^{\rm e}_{4i} &= (-1)^{d-3} \tilde B_{i0} E_0 + (-1)^{d-3} \tilde B_{ij} E_j \cr
&= (- F_{ij} \delta \beta_j) (- E_i \delta\beta_i) + (-1)^{d-3} \tilde B_{ij} (E_j + \delta E_j + F_{jk} \delta \beta_k) = (-1)^{d-3} \tilde B_{ij} E_j.
\end{align}
The last viscous term in the vector part is
\begin{align}
\mathfrak V^{\rm e}_{5\mu} = \frac{(-1)^{d-3}}{(d-3)!} \epsilon_{\mu\nu\rho\sigma_1\cdots\sigma_{d-3}} Du^\nu u^\rho B^{\sigma_1\cdots\sigma_{d-3}} = (-1)^{d-3} \tilde B_{\mu\nu} Du^\nu \to (-1)^{d-3} \tilde B_{ij} \partial_0 \beta_j,
\end{align}
whose spatial component turns to $\epsilon_{ij} \partial_0 \beta_j B$ and $- \epsilon_{ijk} \partial_0 \beta_j B_k$ separately in $d=3$ and 4 dimensions. The
\begin{align}
(\mathfrak V^{\rm e}_5)_0 &= (-1)^{d-3} \tilde B_{0i} Du^i = F_{ij} \delta \beta_j \partial_0 \beta_i = 0 + \mathcal O(\partial^3), \cr
\mathfrak V^{\rm e}_{5i}  &= (-1)^{d-3} \tilde B_{i0} Du^0 + (-1)^{d-3} \tilde B_{ij} Du^j \cr
&= (- F_{ij} \delta \beta_j) (\delta \beta_i \partial_0 \beta_i) + (-1)^{d-3} \tilde B_{ij} (\partial_0 \beta_j + \delta \partial_0 \beta_j) = (-1)^{d-3} \tilde B_{ij} \partial_0 \beta_j
\end{align}

The lowest order expansions of the temporal components of all the vector viscous terms appears at least at the third order, thus equal 0 as we only keep the second order. The nonlinear vector viscous terms describe the interactions between the external electromagnetic field and different kinds of hydrodynamic modes.

There are only two viscous tensors associated with the external electromagnetic field, the viscous tensor of the electric field is defined the same as in \cite{Megias1304}
\begin{align}
\mathfrak T^E_{\mu\nu} = E_{\langle \mu} E_{\nu \rangle} = E_\mu E_\nu - \frac1{d-1} P_{\mu\nu} E_\rho^2 \to E_i E_j - \frac1{d-1} \delta_{ij} E_k^2.
\end{align}
This by itself gives 0 when $d=2$, so it is valid for $d \geq 3$. The viscous tensor of magnetic field should be defined via $\tilde B_{\mu\nu}$ as
\begin{align}
\mathfrak T^B_{\mu\nu} = - \tilde B_{\langle\mu}^{~~\rho} \tilde B_{\nu\rangle\rho} = - \tilde B_{\mu\rho} \tilde B_\nu^{~\rho} + \frac1{d-1} P_{\mu\nu} \tilde B_{\rho\sigma}^2 \to - \tilde B_{ik} \tilde B_{jk} + \frac1{d-1} \delta_{ij} \tilde B_{kl}^2.
\end{align}
This definition is valid in all dimensions of $d\geq 4$. It is 0 when $d=3$, and it can be rewritten as $\mathfrak T^B_{\mu\nu} = B_\mu B_\nu - \frac13 P_{\mu\nu} B_\rho^2$ when $d=4$.

As one can check, all the vectors and tensors constructed from the external electromagnetic field are transverse to the fluid velocity $u^\mu$, we list all the viscous terms associated with the external electromagnetic field in \cref{tab: viscous terms of EM field}.
\begin{table}[]
\renewcommand{\arraystretch}{1.38}
\centering
\begin{tabular}{|>{\centering\arraybackslash}m{18mm}|p{70mm}|l|}
  \hline
   & \multicolumn{1}{c|}{Covariant Forms} & \multicolumn{1}{c|}{Spatial Components} \\ \hline
   & $\mathbf{s}^{\rm e} = \partial^\mu_{\bot} E_\mu - (-1)^{d-3} \tilde B_{\mu\nu} \Omega^{\mu\nu}$ & $\mathbf{s}^{\rm e} = \partial_i E_i$  \\
   & $\mathfrak S^{\rm e}_1 = E_\mu^2$ & $\mathfrak S^{\rm e}_1 = E_i^2$ \\
  Scalars & $\mathfrak S^{\rm e}_2 = E_\mu Du^\mu$ & $\mathfrak S^{\rm e}_2 = E_i \partial_0 \beta_i$ \\
   & $\mathfrak S^{\rm e}_3 = \frac12 \tilde B_{\mu\nu}^2$ & $\mathfrak S^{\rm e}_3 = \frac12 \tilde B_{ij}^2$ \\
   & $\mathfrak S^{\rm e}_4 = (-1)^{d-3} \tilde B_{\mu\nu} \Omega^{\mu\nu}$ & $\mathfrak S^{\rm e}_4 = (-1)^{d-3} \Omega_{ij} \tilde B_{ij}$ \\ \hline
   & $\mathbf{v}^{\rm e}_{1\mu} = P_\mu^\nu DE_\nu - (-1)^{d-3} \tilde B_{\mu\nu} Du^\nu$ & $\mathbf{v}^{\rm e}_{1i} = \partial_0 E_i$ \\
   & $\begin{aligned} \textstyle \mathbf{v}^{\rm e}_{2\mu} =&\, \frac{(-1)^{d-3}}{(d-3)!} \epsilon_{\mu\nu\rho\sigma_1\cdots\sigma_{d-3}} u^\rho \partial_{\bot}^\nu B^{\sigma_1\cdots\sigma_{d-3}} \\
  &\textstyle - \Omega_{\mu\nu} E^\nu + \sigma_{\mu\nu} E^\nu - \frac{d-2}{d-1} E_\mu \partial u \end{aligned}$ & $\mathbf{v}^{\rm e}_{2i} = \partial_j F_{ij}$
   \\
   & $\mathfrak V^{\rm e}_{1\mu} = \Omega_{\mu\nu} E^\nu$ & $\mathfrak V^{\rm e}_{1i} = \Omega_{ij} E_j$ \\
   \raisebox{1.6ex}{Vectors} & $\mathfrak V^{\rm e}_{2\mu} = \sigma_{\mu\nu} E^\nu$ & $\mathfrak V^{\rm e}_{2i} = \sigma_{ij} E_j$
  \\
   & $\mathfrak V^{\rm e}_{3\mu} = E_\mu \partial u$ &  $\mathfrak V^{\rm e}_{3i} = E_i \partial \beta$
  \\
   & $\mathfrak V^{\rm e}_{4\mu} = (-1)^{d-3} \tilde B_{\mu\nu} E^\nu$ & $\mathfrak V^{\rm e}_{4i} = (-1)^{d-3} \tilde B_{ij} E_j$
  \\
   & $\mathfrak V^{\rm e}_{5\mu} = (-1)^{d-3} \tilde B_{\mu\nu} Du^\nu$ & $\mathfrak V^{\rm e}_{5i} = (-1)^{d-3} \tilde B_{ij} \partial_0 \beta_j$
  \\ \hline
  \raisebox{-1.6ex}{Tensors} & $\mathfrak T^E_{\mu\nu} = E_\mu E_\nu - \frac1{d-1} P_{\mu\nu} E_\rho^2$ & $\mathfrak T^E_{ij} = E_i E_j - \frac{1}{d-1} \delta_{ij} E_k^2$ \\
  & $\mathfrak T^B_{\mu\nu} = - \tilde B_{\mu\rho} \tilde B_\nu^{~\rho} + \frac1{d-1} P_{\mu\nu} \tilde B_{\rho\sigma}^2$ & $\mathfrak T^B_{ij} = -\tilde B_{ik} \tilde B_{jk} + \frac{1}{d-1} \delta_{ij} \tilde B_{kl}^2$ \\
  \hline
\end{tabular}
\caption{\label{tab: viscous terms of EM field} All second order viscous terms containing external electromagnetic field that are relevant in this work.}
\end{table}

\section{The second order perturbations and solutions}

\subsection{The Navier-Stokes equations}

Ref. \cite{Wu2111} calculates all seven dynamical second order transport coefficients yet it does not present the differential equations for all the second order metric perturbations. In this section, we will offer the explicit general form of them and solve the second order perturbations in both the metric and the vector probe.

The second order expanded form of the global on-shell metric \cref{eq: global on-shell metric rAdS} can be found in \cite{Wu2111,Wu2412}, and will not be recorded here. When expanded to the second order, the covariant form of the bulk vector probe with solved first order perturbations becomes
\begin{align}\label{eq: Amu 2nd order expansion}
A_0(x,r) &= \delta e_0 + \frac12 \delta^2 e_0 - F_a(r) E_i(0) \delta \beta_i - b^{(2)}(r), \cr
A_i(x,r) &= \delta e_i + \frac12 \delta^2 e_i + F_a(r) \left( E_i(0) + \delta E_i(0) + F_{ij}(0) \delta \beta_j \right) + \delta F_a(r) E_i(0) + a^{(2)}_i(r).
\end{align}

In the framework of the fluid/gravity correspondence, the derivations of differential equation of the second order and the Navier-Stokes equations will need the second order constraint equation $\partial_\mu \partial^\rho T^{(0)}_{\rho\nu} = 0$. Its components give six constraints among the terms composed of derivatives of $r_H$ and $u^\mu$, that can be found in \cite{Wu2111}. These constraints are also unaffected by the vector probe, and they are useful in deriving the Navier-Stokes equations.

The Navier-Stokes equations can be derived from the $\mu$-components of the constraint equation $(E_{MN} - T_{MN}) (dr)^N = 0$ with $(dr)^N = g^{NP} (dr)_P = g^{NP} \delta^P_r = g^{Nr}$. By taking $\mu=0$, one has
\begin{align}
\partial_0 r_H^{(1)} =&\; \left[ \frac2{p(p+1)} r^p - \frac1{2p} F + \frac1{p(p+1)} r^{p+2} f F' - \frac2{p+1} r^{p+1} f F_j + \frac1{p+1} r^{p+1} F_k \right] (\mathbf s_2 + \mathfrak S_1) \cr
&+ \bigg[ \frac2{p(p+1)(p-q)} r^p - \frac1{2p^2} F + \frac{3p-2q}{p^2(p+1)(p-q)} r^{p+2} F' + \frac1{p^2 (p+1)} r^{p+3} f F'' \cr
&- \frac2{p(p+1)} r^{p+1} f F_j - \frac2{p(p+1)} r^{p+2} f F'_j + \frac1{p(p+1)} r^{p+1} F_k \bigg] \mathfrak S_3 \cr
&+ \left[ \frac2{p(p+1)} r^p + \frac1{p(p+1)} r^{p+2} f F' \right] \mathfrak S_5 + \left[ \frac1{p(p+1)} r^{p-2} - \frac1{p(p+1)} r^p f F'_a \right] \mathfrak S^{\rm e}_1,
\end{align}
where $F$, $F_j$ and $F_k$ are from the first order solutions of the metric perturbations that can be found in \cite{Wu2111,Wu2412}. After substituting the explicit form of these functions, we obtain
\begin{align}\label{eq: NS eq 0}
\partial_0 r_H^{(1)} = \frac{2q}{p^2(p+1)(p-q)} \mathfrak S_3 + \frac{2}{p(p+1)} \mathfrak S_5 + \frac{1}{p(p+1)} \mathfrak S^{\rm e}_1.
\end{align}
The spatial components of all viscous terms constructed from the radius of horizon $r_H$, the fluid velocity $u^\mu$ and the external electromagnetic field $E_\mu$ and $\tilde B_{\mu\nu}$ can be found in \cref{tab: list of all 2nd order spatial viscous terms}.
The $i$-components of $(E_{\mu N} - T_{\mu N}) (dr)^N = 0$ gives the equation
\begin{align}
\partial_i r_H^{(1)} &= \bigg[ - \frac2{p+1} r^p - \frac1{p+1} r^{p+2} f F' + \frac{p-q}{(p+1)(p-q-1)} \left( 2p r^{p+1} - (p-1) \right) F_j \cr
&- \frac{p (p-q)}{(p+1)(p-q-1)} r^{p+1} F_k - \frac{p-q}{(p+1) (p-q-1)} r^{p+2} F'_k \bigg] \mathbf v_{4i} \cr
&+ \bigg[ \frac{p-q}{(p+1)(p-q-1)} \left( 2p r^{p+1} - (p-1) \right) F_j - \frac{p (p-q)}{(p+1)(p-q-1)} r^{p+1} F_k \cr
&- \frac{p-q}{(p+1) (p-q-1)} r^{p+2} F'_k \bigg] \mathbf v_{5i} + \bigg[ \frac{(2p+1)(p-q) - 2p+1}{(p+1) (p-q)} r^p  \cr
&- \frac{p(p-q) - 2p+1}{2(p+1) (p-q)} r F' + \frac{(2p+1)(p-q) - 2p+1}{2(p+1) (p-q)} r^{p+1} F' - \frac{(p-1)(p-q+1)}{(p+1)(p-q)} F_j \cr
&- \frac{2p^2(p-q) - 2p}{(p+1)(p-q)} r^{p+1} F_j + \frac{p^2(p-q) - p}{(p+1)(p-q)} r^{p+1} F_k + \frac{(p-1)(p-q) - 1}{(p+1)(p-q)} r^{p+2} F'_k \bigg] \mathfrak V_{1i} \cr
&+ \bigg[ - \frac3{p+1} r^p - \frac3{2(p+1)} r^{p+2} f F' - \frac{p-1}{p+1} F_j + \frac{2p}{p+1} r^{p+1} F_j - \frac{p}{p+1} r^{p+1} F_k \cr
&- \frac1{p+1} r^{p+2} F'_k \bigg] \mathfrak V_{2i} + \bigg[ - \frac{2p-1}{p+1} r^p - \frac{2p-1}{2(p+1)} r^{p+2} f F' - \frac{p-1}{p+1} F_j + \frac{2p}{p+1} r^{p+1} F_j \cr
&- \frac{p}{p+1} r^{p+1} F_k - \frac1{p+1} r^{p+2} F'_k \bigg] \mathfrak V_{3i} + \left[ \frac1{p+1} r^{p-2} - \frac1{p+1} r^p f F'_a \right] \mathfrak V^{\rm e}_{4i}.
\end{align}
It takes the following form after substituting the explicit form of all the functions
\begin{align}\label{eq: NS eq i}
\partial_i r_H^{(1)} =&\; \frac{2q \mathbf v_4 + 2(p-q)(p-1) \mathbf v_5}{p(p+1)(p-q-1)}+ \frac{(p-1)(p-2q+2) - pq}{p(p-q)(p+1)} \mathfrak V_1 \cr
&- \frac{p+2}{p(p+1)} \mathfrak V_2 - \frac{2p^2 - 3p + 2}{p(p+1)} \mathfrak V_3 + \frac{1}{p+1} \mathfrak V^{\rm e}_{4i}.
\end{align}
The appearance of $\mathfrak S^{\rm e}_1 = E_i^2$ and $\mathfrak V^{\rm e}_{4i} = (-1)^{d-3} \tilde B_{ij} E_j$ in the Navier-Stokes equations \cref{eq: NS eq 0,eq: NS eq i} comes from the right hand side of $\partial_\nu T^{\mu\nu} = F^{\mu\nu} J_\nu$, such that $F^{0\nu} J_\nu = F^{0i} J_i = E_i E_i = \mathfrak S^{\rm e}_1$ and $F^{i \nu} J_\nu = F^{ij} J_j = (-1)^{d-3} \tilde B_{ij} E_j = \mathfrak V^{\rm e}_{4i}$.

Another observation regarding \cref{eq: NS eq 0,eq: NS eq i} is that the coefficients of $\mathfrak S^{\rm e}_1$ and $\mathfrak V^{\rm e}_{4i}$ are the same as those in \cite{Wu2412} (up to a minus sign), in which the external field is scalar.

\begin{table}[]
\renewcommand{\arraystretch}{1.38}
\centering
\begin{tabular}{|l|l|l|}
  \hline
  Scalars of $\mathrm{SO}(d-1)$    &   \multicolumn{1}{c|}{Vectors of $\mathrm{SO}(d-1)$}   &  \multicolumn{1}{c|}{Tensors of $\mathrm{SO}(d-1)$}   \\ \hline
 $\mathbf{s}_1=\frac1{r_H}\partial_0^2r_H$          & $\mathbf{v}_{1i} = \frac1{r_H} \partial_0\partial_i r_H$ & $\mathbf{t}_{1ij} = \frac1{r_H} \partial_i\partial_j r_H - \frac1{d-1} \delta_{ij} \mathbf{s}_3$ \\
  $\mathbf{s}_2 = \partial_0\partial_i\beta_i$           & $\mathbf{v}_{2i} = \partial_0^2\beta_i$       & $\mathbf{t}_{2ij} = \partial_0 \Omega_{ij}$ \\
  $\mathbf{s}_3 = \frac1{r_H}\partial_i^2r_H$        & $\mathbf{v}_{3i} = \partial_j^2\beta_i$        & $\mathbf{t}_{3ij} = \partial_0\sigma_{ij}$ \\
  $\mathfrak S_1 = \partial_0\beta_i\partial_0\beta_i$ & $\mathbf{v}_{4i}=\partial_j\Omega_{ij}$      & $\mathfrak T_{1ij} = \partial_0\beta_i\partial_0\beta_j - \frac1{d-1} \delta_{ij} \mathfrak S_1$ \\
  $\mathfrak S_2 = \epsilon_{ijk} \partial_0 \beta_i \partial_j \beta_k$  & $\mathbf{v}_{5i} = \partial_j\sigma_{ij}$  & $\mathfrak T_{2ij} = \sigma_{[i}^{~~k} \Omega_{j]k}$ \\
  $\mathfrak S_3 = (\partial_i\beta_i)^2$                    & $\mathfrak V_{1i} = \partial_0\beta_i\partial\beta$     & $\mathfrak T_{3ij} = \Omega_{ij} \partial \beta$ \\
  $\mathfrak S_4 = \Omega_{ij} \Omega_{ij}$          &  $\mathfrak V_{2i} = \partial_0\beta_j \Omega_{ij}$  & $\mathfrak T_{4ij}=\sigma_{ij}\partial\beta$ \\
  $\mathfrak S_5=\sigma_{ij}\sigma_{ij}$                  & $\mathfrak V_{3i} = \partial_0\beta_j \sigma_{ij}$  & $\mathfrak T_{5ij} = \Omega_i^{~k} \Omega_{jk} - \frac1{d-1} \delta_{ij} \mathfrak S_4$ \\    \cline{1-2}
  $\mathbf{s}^{\rm e} = \partial_i E_i$       &  $\mathbf{v}^{\rm e}_{1i} = \partial_0 E_i$  &  $\mathfrak T_{6ij} = \sigma_i^{~k}\sigma_{jk} - \frac1{d-1} \delta_{ij} \mathfrak S_5$ \\
  $\mathfrak S^{\rm e}_1 = E_i^2$              &  $\mathbf{v}^{\rm e}_{2i} = \partial_j F_{ij}$  & $\mathfrak T_{7ij} = \sigma_{(i}^{~~k} \Omega_{j)k}$ \\   \cline{3-3}
  $\mathfrak S^{\rm e}_2 = E_i \partial_0 \beta_i$  &  $\mathfrak V^{\rm e}_{1i} = \Omega_{ij} E_j$  &  $\mathfrak T^E_{ij} = E_i E_j - \frac{1}{d-1} \delta_{ij} E_k^2$ \\
  $\mathfrak S^{\rm e}_3 = \frac12 \tilde B_{ij}^2$  &  $\mathfrak V^{\rm e}_{2i} = \sigma_{ij} E_j$  &  $\mathfrak T^B_{ij} = - \tilde B_{ik} \tilde B_{jk} + \frac{1}{d-1} \delta_{ij} \tilde B_{kl}^2$  \\
  $\mathfrak S^{\rm e}_4 = (-1)^{d-3} \tilde B_{ij} \Omega_{ij}$ & $\mathfrak V^{\rm e}_{3i} = E_i \partial \beta$  & \\
                                                                                                  &  $\mathfrak V^{\rm e}_{4i} = (-1)^{d-3} \tilde B_{ij} E_j$  &          \\
                                                                                                  &  $\mathfrak V^{\rm e}_{5i} = (-1)^{d-3} \tilde B_{ij} \partial_0 \beta_j$  &          \\ \hline
\end{tabular}
\caption{\label{tab: list of all 2nd order spatial viscous terms} The spatial components of all viscous terms constructed from $r_H$, $\beta_i$, $E_i$ and $\tilde B_{ij}$. Here $\tilde B_{ij}$ is the Hodge dual of the completely antisymmetric tensorial magnetic field in $d$-dimensional spacetime $B_{i_1 \cdots i_{d-3}}$.}
\end{table}

\subsection{The metric perturbations}

After we substitute the second order expansion of \cref{eq: global on-shell metric rAdS} into the Einstein equation \cref{eq: Einstein equation}, the tensor perturbation satisfies
\begin{align}\label{eq: alpha(ij) diff eq}
\partial_r (r^{p+2} f \partial_r \alpha_{ij}^{(2)}) &= \left[ 2(p-2)r^{p-2} - p r^{p-1} F - 2r^p F' \right] (\mathbf t_{3ij} + \mathfrak T_{1ij}) + \bigg[ \frac{2(p+q-2)}{p-q} r^{p-2}  \cr
& + \left( 2p-1-\frac{4p}{p-q} \right) r^{p-1} F - \left( 3+\frac4{p} \right) r^p F' - \frac2{p} r^{p+1} F''  \cr
& + (r^{p+2} f)' FF' + r^{p+2} f FF'' + 2p r^{p-1} F_j + 2p(p+1) r^p FF_j + 2(r^{p+2}f)' F'F_j  \cr
& - \left( 2p r^{p+1} - (p-1) \right) FF_j' + r^{p+2} f F'F_j' + 2r^{p+2} f F''F_j + p(p+1) r^p FF_k  \cr
& - (p+2) r^{p+1} F'F_k + 2(p+1) r^{p+1} FF_k' - r^{p+2} F'F_k' - r^{p+2} F''F_k + r^{p+2} FF_k'' \bigg] \mathfrak T_{4ij}  \cr
& - \left( \frac{4}{r^3} + 2(p-1) r^{p-2} \right) \mathfrak T_{5ij} + \Big[ 2(p-1) r^{p-2} - 2p r^{p-1} F + r^{p+2} f F'^2 \Big] \mathfrak T_{6ij} \cr
& - \left( 4r^{p-2} + 2p r^{p-1} F + 4 r^p F' \right) \mathfrak T_{7ij} + \left( 2r^{p-2} F_a' - r^p f F_a'^2 \right) \mathfrak T^E_{ij} + r^{p-4} \mathfrak T^B_{ij}.
\end{align}
The solution can be written as
\begin{align}\label{eq: alpha(ij) solution}
\alpha_{ij}^{(2)}(r) &= \left( \frac1{p+1} + \frac{2}{(p+1)^2} H_\frac{2}{p+1} \right) \frac{1}{r^{p+1}} \left( \mathbf t_{3ij} + \mathfrak T_{1ij} \right) \cr
&+ \left[ \frac{2}{p-q} \frac{1}{r^2} + \left( \frac{p+3p}{p(p+1)(p-q)} + \frac2{p(p+1)^2} H_\frac{2}{p+1} \right) \frac{1}{r^{p+1}} \right] \mathfrak T_{4ij} + \frac{1}{r^2} \mathfrak T_{5ij} \cr
&+ \left[ \frac{1}{r^2} + \frac{2}{p+1} \frac{1}{r^{p+1}} \right] \mathfrak T_{6ij} + \left[ \frac{2}{r^2} + \left( \frac{-2}{p+1} + \frac{4}{(p+1)^2} H_\frac{2}{p+1} \right) \frac{1}{r^{p+1}} \right] \mathfrak T_{7ij} \cr
&+ \left[ - \frac{p-1}{2p(p+1) r^4} + \left( \frac{(p-7) (p-1) \left(r^{p-3}-1\right)}{4 p(p+1) (p-3)} - \frac{(p-1)}{p(p+1)^2} \left(H_{ - \frac{2}{p+1}} - H_{\frac{4}{p+1}} \right) \right) \frac1{r^{p+1}} \right] \mathfrak{T}^E_{ij} \cr
&+ \left[ -\frac{1}{4 (p-3)} \frac1{r^4} + \frac{1}{(p+1) (p-3)} \frac1{r^{p+1}} \right] \mathfrak{T}^B_{ij}.
\end{align}
The last two viscous tensors that are related to the external electric and magnetic fields are the new terms, compared with \cite{Wu2111}. The coefficient functions in front of $\mathfrak{T}^{E,B}_{ij}$ are valid for all the cases that $p\geq 3$, $1\leq q\leq p-1$. One may notice that the coefficient function of $\mathfrak T^B_{ij}$ contains $\frac1{p-3}$, and it is invalid when $p=3$. However, $\mathfrak T^B_{ij}$ does not exist for $p=3$, since the spatial dimensions of the fluid now are $p-q = 2$ or 1. Actually, $\mathfrak T^B_{ij}$ only exists for $p\geq 4$.

The coefficient function of $\mathfrak T^E_{ij}$ in \cref{eq: alpha(ij) solution} is written in a general form for both $p=3$ and $p> 3$. When $p=3$, the factor $\frac{r^{p-3}-1}{p-3}$ will become $\ln r$ under the limit $\lim_{p \to 3} \frac{r^{p-3}-1}{p-3} = \ln r$. While $p> 3$, it can also be written as an expansion via large $r$, similarly as the coefficient function of $\mathfrak T^B_{ij}$. Thus the coefficient function of $\mathfrak T^E_{ij}$ can be written separately as the following two cases:
\begin{align}
\alpha^{(2)}_{ij} \Big|_{E} =
\begin{cases}
  \left[ - \frac{p-1}{4p(p-3)} \frac1{r^4} + \left( \frac{(p-1) (p-7)}{4p(p+1) (p-3)} + \frac{p-1}{p(p+1)^2} \big( H_{ - \frac{2}{p+1}} - H_{\frac{4}{p+1}} \big) \right) \frac1{r^{p+1}} \right] \mathfrak T^E_{ij}, & p> 3 \\
  \left( -\frac1{16} + \frac{\ln 2}8 - \frac{\ln r}4 \right) \frac1{r^4} \mathfrak T^E_{ij}, & p=3
\end{cases}
\end{align}

The differential equation for the second order vector perturbation is
\begin{align}
\partial_r (r^{p+2} \partial_r w_i^{(2)}) =&\; \left[ 2r^{p-2} - r^p F' + \frac{p(p-q)}{p-q-1} r^{p-1} F_j - \frac{p-q}{p-q-1} r^p F_j' \right] \mathbf v_{4i} \cr
&+ \left[ \frac{p(p-q)}{p-q-1} r^{p-1} F_j - \frac{p-q}{p-q-1} r^p F_j' \right] \mathbf v_{5i} + \bigg[ - \frac{p-q-1}{p-q} r^{p-2} \cr
&+ \left( \frac32 + \frac{2p-1}{2(p-q)} \right) r^p F' + r^{p+1} F'' - \frac{p(2p-2q+1)}{p-q} r^{p-1} F_j \cr
&- \left( p-1 - \frac1{p-q} \right) r^p F_j' + r^{p+1} F_j'' \bigg] \mathfrak V_{1i} \cr
&+ \left[ (5-2p)r^{p-2} + \frac32 r^p F' - pr^{p-1} F_j - r^p F_j' \right] \mathfrak V_{2i} \cr
&+ \left[ r^{p-2} + \left( p-\frac12 \right) r^p F' - p r^{p-1} F_j + r^p F_j' \right] \mathfrak V_{3i} + r^{p-2} F_a' \mathfrak V^{\rm e}_{4i},
\end{align}
in which the last term is the contribution of the external electromagnetic field. When the spatial dimensions of the fluid is $p-q=3$, $\mathfrak V^{\rm e}_{4i} = - \epsilon_{ijk} E_j B_k$, thus it is the vector product of the electric and magnetic field. We can not find a unified general form of the solution valid for both the cases of $p>3$ and $p=3$, therefore, the solution is presented separately as follows:
\begin{align}
w_i^{(2)}(r) &= \frac{1}{p-q}\frac{1}{r^2} \mathfrak V_{1i} + \frac{1}{r^2} \mathfrak V_{2i} + \frac{1}{r^2} \mathfrak V_{3i} - \frac1{4(p-3)} \frac1{r^4} \mathfrak V^{\rm e}_4, & p > 3, \cr
w_i^{(2)}(r) &= \frac{1}{3-q}\frac{1}{r^2} \mathfrak V_{1i} + \frac{1}{r^2} \mathfrak V_{2i} + \frac{1}{r^2} \mathfrak V_{3i} - \left( \frac1{16} + \frac{\ln r}4 \right) \frac1{r^4} \mathfrak V^{\rm e}_4. & p=3
\end{align}
Here only $\mathfrak V_{1i}$ is left when the spatial dimension of the fluid is $p-q=1$.

The equations governing the scalar perturbations are coupled. The first one is the $r$-component of the constraint $(E_{MN} - T_{MN})(dr)^N=0$. After the second order expanded form of \cref{eq: global on-shell metric rAdS} is substituted into $(E_{rN} - T_{rN})(dr)^N=0$, we have
\begin{align}
&\quad~~ (r^{p+1}k_{(2)})' - 2(p+1)r^p j_{(2)} + (p-q) \left(r^{p+1} - \frac{p-1}{2p} \right) h_{(2)}' \cr
&= \left( \frac{2p-2}{p} r^{p-2} - r^{p-1} F - \frac1{p} r^p F' \right) \mathbf s_2 - \left( \frac{(p-1)(p-2)}{p} r^{p-2} + r^{p-1} F + \frac1{p} r^p F' \right) \mathfrak S_1 \cr
&+ \bigg[ \frac{p+q-1}{p(p-q)} r^{p-2} - \frac1{p} r^{p-1} F - \frac{2(p+1)}{p^2} r^p F' - \frac1{p^2} r^{p+1} F'' - \frac{p-q-1}{4p(p-q)} r^{p+2} f F'^2 \cr
&+ \frac1{p-q} \left( r^{p+1} - \frac{p-1}{2p} \right) FF' + 2r^{p-1} F_j - 3(p+1) r^p F_j^2 + \left( 2r^{p+1} - \frac{p-1}{p} \right) F'F_j \cr
&- r^{p+1} F'F_k - \frac1{2p} r^{p+2} F'F_k' + 2(p+1) r^p F_jF_k + 2r^{p+1} F_jF'_k \bigg] \mathfrak S_3 \cr
&- \left( \frac1{pr^3} + 2r^{p-2} \right) \mathfrak S_4 + \left[ \frac{2p-1}{p} r^{p-2} + \left( r^{p+1} - \frac{p-1}{2p} \right) FF' + \frac1{4p} r^{p+2} f F'^2 \right] \mathfrak S_5 \cr
&+ \frac{1}{2p} r^p f {F_a'}^2 \mathfrak S^{\rm e}_1 - \frac{1}{2p} r^{p-4} \mathfrak S^{\rm e}_3.
\end{align}
The second differential equation is from the $rr$-component of the Einstein equation, which gives
\begin{align}
&\quad~~ (p-q)r h''_{(2)} + 2(p-q) h'_{(2)} - 2p j'_{(2)} \cr
&= \left[ \frac2{p-q} FF' + \frac1{p-q} rFF'' + \frac1{2(p-q)}r F'^2 - 2p F_jF_j' + rF'F_j' \right] \mathfrak S_3 + \frac2{r^3} \mathfrak S_4 \cr
&+ \left[ 2FF' + rFF'' + \frac12 rF'^2 \right] \mathfrak S_5 - \frac1{r} F_a'^2 \mathfrak S^{\rm e}_1.
\end{align}
The EOM of the dilaton \cref{eq: EOM varphi} gives the third one as follows
\begin{align}
&\quad~~ (r^{p+1}k_{(2)})' - r^{p+1}f j_{(2)}' - 2(p+1)r^p j_{(2)} + \frac12 (p-q) r^{p+1} f h_{(2)}' \cr
&= \left( r^{p-2} - \frac12 r^{p-1} F \right) \mathbf s_2 - \left( (p-2) r^{p-2} + \frac12 r^{p-1} F \right) \mathfrak S_1 + \bigg[ \frac1{p-q} r^{p-2} - \frac1{2p} r^{p-1} F - \frac1{2p} r^p F' \cr
&+ \frac1{2(p-q)} r^{p+1} f FF' + r^{p-1} F_j - 3(p+1) r^p F_j^2 - 3r^{p+1} f F_jF_j' + r^{p+1} f F'F_j - \frac12 r^{p+1} F'F_k \cr
&+ 2(p+1) r^p F_jF_k + r^{p+1} F_j'F_k + 2r^{p+1} F_jF'_k \bigg] \mathfrak S_3 - r^{p-2} \mathfrak S_4 + \left( r^{p-2} + \frac12 r^{p+1} f FF' \right) \mathfrak S_5 \cr
&+ \left( - \frac1{p} r^{p-2} F_a' + \frac{1}{2p} r^p f {F_a'}^2 \right) \mathfrak S^{\rm e}_1 + \frac{1}{2p} r^{p-4} \mathfrak S^{\rm e}_3.
\end{align}
Here the newly appeared scalar viscous terms in these equations are $\mathfrak S^{\rm e}_1 = E_i^2$ and $\mathfrak S^{\rm e}_3 = \frac12 \tilde B_{ij}^2$, the former is valid for all spatial dimensions while the latter for $p-q\geq 2$.

After making appropriate linear combination of the three differential equations of the scalar perturbations, one can eliminate $j_{(2)}$ and $k_{(2)}$ and solve $h_{(2)}$ as the unified general form:
\begin{align}
h^{(2)}(r) =& \left[ \frac{1}{(p+1)(p-q)} + \frac{2}{(p+1)^2 (p-q)} H_{\frac{2}{p+1}} \right] \frac{1}{r^{p+1}} (\mathbf s_2 + \mathfrak S_1) \cr
&+ \left[ \frac{1}{(p-q)^2} \frac{1}{r^2} + \left( \frac{-(p-3q)}{p(p+1)(p-q)^2} + \frac{2}{p(p+1)^2 (p-q)} H_{\frac{2}{p+1}} \right)
\frac{1}{r^{p+1}} \right] \mathfrak S_3 \cr
&+ \frac{1}{p-q}\frac{1}{r^2}\,\mathfrak S_4 + \left[ \frac{1}{p-q}\frac{1}{r^2} + \frac{2}{(p+1)(p-q)}\frac{1}{r^{p+1}} \right] \mathfrak S_5 \cr
&+ \left[ - \frac{1}{2 (p+1) (p-q)r^4} + \left( \frac{(p-7) (r^{p-3}-1)}{4 (p+1) (p-q) (p-3)} - \frac{H_{-\frac{2}{p+1}} - H_{\frac{4}{p+1}}}{(p+1)^2 (p-q)} \right) \frac1{r^{p+1}}  \right] \mathfrak{S}^{\rm e}_1 \cr
&+ \left[ \frac{1}{2 (p+1) (p-q)r^4} + \frac{2 \left(r^{p-3}-1\right)}{(p+1) (p-q) (p-3) r^{p+1}} \right] \mathfrak{S}^{\rm e}_3
\end{align}
The terms that associated with the external electromagnetic field can also be written separately for $p>3$ and $p=3$:
\begin{align}
h^{(2)}_{\rm e}(r) =& \left[ - \frac{1}{4(p-q)(p-3)}\frac{1}{r^4} + \left( \frac{7-p}{4(p+1) (p-q) (p-3)} - \frac{H_{-\frac{2}{p+1}} - H_{\frac{4}{p+1}}}{(p+1)^2 (p-q)} \right) \frac{1}{r^{p+1}} \right] \mathfrak{S}^{\rm e}_1 \cr
&+ \left[ \frac{1}{4(p-q)(p-3)}\frac{1}{r^4} -\frac{1}{(p+1) (p-q) (p-3)}\frac{1}{r^{p+1}} \right] \mathfrak{S}^{\rm e}_3, \qquad p > 3 \cr
h^{(2)}_{\rm e}(r) =& \left( - \frac1{32} + \frac{\ln 2}{16} - \frac18 \ln r \right) \frac{1}{r^4} \mathfrak{S}^{\rm e}_1 + \left( \frac1{16} + \frac14 \ln r \right) \frac{1}{r^4} \mathfrak{S}^{\rm e}_3, \qquad\quad~ p=3
\end{align}
In the solution of $\alpha^{(2)}_{ij}$, the coefficient function of $\mathfrak T^B_{ij}$ is only written as the form for $p > 3$. This is because the spatial dimensions for $p=3$ can only be 2 and 1, where $\mathfrak T^B_{ij}$ can not exist. But $\mathfrak{S}^{\rm e}_3$ can exist when $p-q=2$, that is why we also need to distinguish between the cases $p>3$ and $p=3$.

The solution of $j^{(2)}$ can be written in the unified general form as
\begin{align}
j^{(2)}(r) =& \left[ \frac1{2(p+1)} + \frac{1}{(p+1)^2} H_{\frac{2}{p+1}} \right] \frac{1}{r^{p+1}} (\mathbf s_2 + \mathfrak S_1) \cr
&+ \left[ \frac{-(p-3q)}{p(p+1) (p-q)} + \frac1{p(p+1)^2} H_\frac{2}{p+1} \right] \frac{1}{r^{p+1}} \mathfrak S_3 + \frac{1}{(p+1) r^{p+1}} \mathfrak S_5 \cr
&+ \left[ - \frac1{4p(p+1)r^4} - \frac{(p-7) (r^{p-3} - 1)}{8(p+1) (p-3)} \frac1{r^{p+1}} + \frac{H_\frac{-2}{p+1} - H_\frac4{p+1}}{2(p+1)^2} \frac1{r^{p+1}} \right] \mathfrak S^{\rm e}_1 \cr
&+ \left[ \frac1{4p(p+1)} \frac1{r^4} - \frac{r^{p-3}-1}{(p+1) (p-3)} \frac1{r^{p+1}} \right] \mathfrak S^{\rm e}_3,
\end{align}
whose external field related parts can also be divided into situations that $p> 3$ and $p=3$:
\begin{align}
j^{(2)}_{\rm e} =& \left[ \frac{6-p}{8p(p-3)} \frac1{r^4} + \left( \frac{p-7}{8(p+1) (p-3)} + \frac{H_\frac{-2}{p+1} - H_\frac4{p+1}}{2(p+1)^2} \right) \frac1{r^{p+1}} \right] \mathfrak S^{\rm e}_1 \cr
&+ \left[ \frac{-3}{8p(p-3)} \frac1{r^4} + \frac1{2(p+1) (p-3)} \frac1{r^{p+1}} \right] \mathfrak S^{\rm e}_3, \qquad\qquad\quad~~ p > 3 \cr
j^{(2)}_{\rm e} =& \left( - \frac5{96} - \frac1{16} \ln 2 + \frac{\ln r}8 \right) \frac1{r^4} \mathfrak S^{\rm e}_1 + \left( \frac1{48} - \frac{\ln r}4 \right) \frac1{r^4} \mathfrak S^{\rm e}_3, \qquad  p=3
\end{align}
The solution of $k^{(2)}$ does not have a unified form, for the cases of $p>3$, it reads
\begin{align}
k^{(2)}(r) =& \left[ \frac1{p(p+1)} + \frac{2}{p(p+1)^2} H_{\frac{2}{p+1}} \right] \frac{1}{r^{p+1}} \mathbf s_2 \cr
&+ \left[ - \frac1{r^2} + \left( \frac1{p(p+1)} + \frac{2}{p(p+1)^2} H_{\frac{2}{p+1}} \right) \frac1{r^{p+1}} \right] \mathfrak S_1 \cr
&+ \left[ \frac{-p+3q}{p^2 (p+1) (p-q)} + \frac2{p^2 (p+1)^2} H_\frac2{p+1} \right] \frac1{r^{p+1}} \mathfrak S_3 + \frac2{p (p+1)} \frac1{r^{p+1}} \mathfrak S_5 \cr
&+ \left[ - \frac1{4(p-3)} \frac1{r^4} + \left( \frac{7-p}{4p (p+1) (p-3)} - \frac{H_\frac{-2}{p+1} - H_\frac4{p+1}}{p(p+1)^2} \right) \frac1{r^{p+1}} \right] \mathfrak S^{\rm e}_1 \cr
&- \frac2{p(p+1) (p-3)} \frac1{r^{p+1}} \mathfrak S^{\rm e}_3.
\end{align}
For $p=3$, the terms associated with the external field in the above become
\begin{align}
k^{(2)}_{\rm e} = \left( - \frac5{48} + \frac{\ln 2}{24} - \frac{\ln r}4 \right) \frac1{r^4} \mathfrak S^{\rm e}_1 + \frac1{24r^4} \mathfrak S^{\rm e}_3.
\end{align}

\subsection{The perturbations of the probe vector field}

Plug the second order expansion of the global on-shell metric \cref{eq: global on-shell metric rAdS} and \cref{eq: Amu 2nd order expansion} into the $r$-component of \cref{eq: EOM A}, one obtains another scalar constraint equation arising form the Maxwell equation of the vector probe
\begin{align}\label{eq: constraint from Maxwell eq}
\mathbf{s}^{\rm e} - (p-3) \mathfrak S^{\rm e}_2 + \mathfrak S^{\rm e}_4 = 0.
\end{align}
The covariant form of the above is
\begin{align}
\partial^\mu_{\bot} E_\mu - (p-3) E_\mu Du^\mu = 0,
\end{align}
which indicates that the transverse divergence of the electric field is proportional to the coupling between the electric field and the fluid acceleration when $p\neq 3$.

The 0-component of Maxwell equation gives a differential equation for $b^{(2)}$:
\begin{align}
\partial_r (r^p \partial_r b^{(2)}) = r^{p-2} F'_a \mathbf{s}^{\rm e} - (p-3) r^{p-2} F'_a \mathfrak S^{\rm e}_2 + \big( r^{p-2} F'_a - r^{p-4} \big) \mathfrak S^{\rm e}_4.
\end{align}
The above can be simplified with \cref{eq: constraint from Maxwell eq}
\begin{align}
\partial_r (r^p \partial_r b^{(2)}) = - r^{p-4} \mathfrak S^{\rm e}_4,
\end{align}
whose solution can be written as
\begin{align}
\begin{cases}
  b^{(2)}(r) = \frac1{2(p-3) r^2} \mathfrak S^{\rm e}_4, & p > 3 \\[.5ex]
  b^{(2)}(r) = \left( \frac14 + \frac{\ln r}2 \right) \frac1{r^2} \mathfrak S^{\rm e}_4. & p=3
\end{cases}
\end{align}
The solution for $p=2$ and $q=1$ is trivial.

The most important perturbation in the vector probe is $a_i^{(2)}$, which determines the electric current of the boundary fluid. Its equation is from the $i$-component of \cref{eq: EOM A}:
\begin{align}
\partial_r (r^p f(r) \partial_r a_i^{(2)}) =&\; - \left[ (p-2) r^{p-3} F_a + 2r^{p-2} F'_a \right] \mathbf v^{\rm e}_{1i} + r^{p-4} \mathbf v^{\rm e}_{2i} \cr
&+ \left[ r^{p-4} - (p-2) r^{p-3} F_a - 2r^{p-2} F'_a \right] \mathfrak V^{\rm e}_{1i} \cr
&+ \left[ - r^{p-4} - (r^{p-2} F)' - (p-2) r^{p-3} F_a + (r^p f F F'_a)' \right] \mathfrak V^{\rm e}_{2i} \cr
&+ \bigg[ \frac{p-q-1}{p-q} r^{p-4} + \frac{p-q-2}{2(p-q)} (r^{p-2} F)' - \frac{(p-2)(2p-q)}{p(p-q)} r^{p-3} F_a \cr
&- \frac{2(p+1)}{p} r^{p-2} F'_a - \frac2{p} r^{p-1} F''_a - \frac{p-q-2}{2(p-q)} (r^p f F F'_a)' + (r^p f F_j F'_a)' \cr
&- (r^p F_k F'_a)' \bigg] \mathfrak V^{\rm e}_{3i} - \left[ (p-4) r^{p-4} + (p-2) r^{p-3} F_a + 2r^{p-2} F'_a \right] \mathfrak V^{\rm e}_{5i}.
\end{align}
The solution of $a_i^{(2)}$ is also valid for $p=2$, $q=1$, with its unified general form is
\begin{align}
a_i^{(2)} =& \left[ - \frac1{2r^2} + \frac{r^{p-3}-1}{2(p-3)} \frac1{r^{p-1}} + \left( \frac3{4(p-1)} + \frac{H_{-\frac2{p+1}} - H_{\frac4{p+1}}}{p^2-1} \right) \frac1{r^{p-1}} \right] \mathbf v^{\rm e}_{1i} \cr
&+ \left[ - \frac1{2(p-1)} - \frac{r^{p-3}-1}{2(p-3)} \right] \frac1{r^{p-1}} \mathbf v^{\rm e}_{2i} + \left[ - \frac1{2r^2} + \left( \frac1{4(p-1)} + \frac{H_{-\frac2{p+1}} - H_{\frac4{p+1}}}{p^2-1} \right) \frac1{r^{p-1}} \right] \mathfrak V^{\rm e}_{1i} \cr
&+ \left[ - \frac1{2r^2} + \left( - \frac1{4(p-1)} + \frac{H_{-\frac2{p+1}} + H_{\frac4{p+1}}}{p^2-1} \right) \frac1{r^{p-1}} \right] \mathfrak V^{\rm e}_{2i} \cr
&+ \left[ - \frac1{2(p-q)} \frac1{r^2} + \left( \frac{6p-7q}{4p(p-1)(p-q)} + { (2p-q)H_{-\frac2{p+1}} - (2p-3q)H_{\frac4{p+1}} \over p(p^2-1)(p-q) } \right) \frac1{r^{p-1}} \right] \mathfrak V^{\rm e}_{3i} \cr
&+ \left[ - \frac3{4(p-1)} + \frac{H_{-\frac2{p+1}} - H_{\frac4{p+1}}}{p^2-1} \right] \frac1{r^{p-1}} \mathfrak V^{\rm e}_{5i}.
\end{align}
Note the factor $\frac{r^{p-3}-1}{p-3}$ exists in the coefficient functions of the linear vector viscous terms $\mathbf v^{\rm e}_{1,2}$. For the situations $p\neq 3$, $a_i^{(2)}$ can be presented as
\begin{align}
a_i^{(2)} =& \left[ \frac{4-p}{2(p-3)} \frac1{r^2} + \left( \frac{p-7}{4(p-1)(p-3)} + \frac{H_{-\frac2{p+1}} - H_{\frac4{p+1}}}{p^2-1} \right) \frac1{r^{p-1}} \right] \mathbf v^{\rm e}_{1i} \cr
&+ \left[ - \frac1{2(p-3)} \frac1{r^2} + \frac1{(p-1)(p-3)} \frac1{r^{p-1}} \right] \mathbf v^{\rm e}_{2i} \cr
&+ \left[ - \frac1{2r^2} + \left( \frac1{4(p-1)} + \frac{H_{-\frac2{p+1}} - H_{\frac4{p+1}}}{p^2-1} \right) \frac1{r^{p-1}} \right] \mathfrak V^{\rm e}_{1i} \cr
&+ \left[ - \frac1{2r^2} + \left( - \frac1{4(p-1)} + \frac{H_{-\frac2{p+1}} + H_{\frac4{p+1}}}{p^2-1} \right) \frac1{r^{p-1}} \right] \mathfrak V^{\rm e}_{2i} \cr
&+ \left[ - \frac1{2(p-q)} \frac1{r^2} + \left( \frac{6p-7q}{4p(p-1)(p-q)} + { (2p-q)H_{-\frac2{p+1}} - (2p-3q)H_{\frac4{p+1}} \over p(p^2-1)(p-q) } \right) \frac1{r^{p-1}} \right] \mathfrak V^{\rm e}_{3i} \cr
&+ \left[ - \frac3{4(p-1)} + \frac{H_{-\frac2{p+1}} - H_{\frac4{p+1}}}{p^2-1} \right] \frac1{r^{p-1}} \mathfrak V^{\rm e}_{5i}.
\end{align}
All the coefficient functions of the above is written as the standard form of expanding via $1/r$. Note also that the case of $p=2$, $q=1$ is also included in the above, in this case, only the non-conformal viscous term $\mathfrak V^{\rm e}_{3i}$ is present. When $p=3$, $a_i^{(2)}$ takes the form
\begin{align}
a^{(2)}_i &= \left( - \frac14 - \frac{\ln 2}{4} + \frac{\ln r}2 \right) \frac1{r^2} \mathbf v^{\rm e}_{1i} + \left( - \frac14 - \frac{\ln r}2 \right) \frac1{r^2} \mathbf v^{\rm e}_{2i} + \left( - \frac12 - \frac{\ln 2}4 \right) \frac1{r^2} \mathfrak V^{\rm e}_{1i} \cr
&+ \left( -\frac12 - \frac{\ln 2}4 \right) \frac1{r^2} \mathfrak V^{\rm e}_{2i} + \left[ - \frac{q}{6(3-q)} - \frac{(6-q)\ln 2}{12(3-q)} \right] \frac1{r^2} \mathfrak V^{\rm e}_{3i} + \left( - \frac12 - \frac{\ln 2}4 \right) \frac1{r^2} \mathfrak V^{\rm e}_{5i}.
\end{align}

\section{The second order results}\label{sec: T and J}

\subsection{The stress-energy tensor}

The holographic definition for the stress tensor of the boundary relativistic fluid can be presented as
\begin{align}\label{eq: definition of stress tensor}
T_{\mu\nu} =&\; \frac{1}{2\kappa_{p-q+2}^2} \lim_{r\to\infty} \Bigg\{ \left( \frac rL \right)^\frac{p(p-q-1)}{p-q} 2\bigg[ K_{\mu\nu} - h_{\mu\nu}K - \frac{p}{L} \left( \frac rL \right)^{-\frac{q}{p-q}} h_{\mu\nu} \bigg] \cr
&+ { \left( \ln \frac{r}{L} \right)^{\delta_{p3}} \over (p-3)^{1-\delta_{p3}} } \left( \frac rL \right)^{p-3} T^{\rm EM}_{c.t.\, \mu\nu} \Bigg\}.
\end{align}
In the above, $\delta_{p3}$ is the Kronecker delta, and
\begin{align}\label{eq: c.t. of external field}
T^{\rm EM}_{c.t.\, \mu\nu} = E_\mu E_\nu - \frac12 E_\rho^2 (P_{\mu\nu} + u_\mu u_\nu) - \tilde B_{\mu\rho} \tilde B_\nu^{~\rho} + \frac14 \tilde B_{\rho\sigma}^2 (P_{\mu\nu} - u_\mu u_\nu) - (\mathfrak V^{\rm e}_{4\mu} u_\nu + \mathfrak V^{\rm e}_{4\nu} u_\mu)
\end{align}
is the counter term for the external electromagnetic field. Unlike the counter term of metric $\frac{p}{L} \left( \frac rL \right)^{-\frac{q}{p-q}} h_{\mu\nu}$ in \cref{eq: definition of stress tensor}, counter term of the external field is not derived from $S_{\rm c.t.}^{\rm EM}$ in \cref{eq: action rAdS BH in CR form}. It is discovered from the divergent parts of the stress tensor.
\cref{eq: c.t. of external field} is valid for all dimensions that $d\geq 2$. Note there is no magnetic field in $d=2$, thus one just need to remove the terms containing $\tilde B_{\mu\nu}$ when $d=2$. The following table lists the forms of $T^{\rm EM}_{c.t.\, \mu\nu}$ in dimensions of $d=2$, 3 and 4.
\begin{table}[H]\renewcommand{\arraystretch}{1.58}
\centering
\begin{tabular}{|c|c|}
\hline
$d=4$ &  $T^{\rm EM}_{c.t.\, \mu\nu} = E_\mu E_\nu + B_\mu B_\nu - \frac12 \left( E_\rho^2 + B_\rho^2 \right) (P_{\mu\nu} + u_\mu u_\nu) - (\mathfrak V^{\rm e}_{4\mu} u_\nu + \mathfrak V^{\rm e}_{4\nu} u_\mu)$   \\ \hline
$d=3$ &  $T^{\rm EM}_{c.t.\, \mu\nu} = E_\mu E_\nu - \frac12 \left( E_\rho^2 + B^2 \right) (P_{\mu\nu} + u_\mu u_\nu) - (\mathfrak V^{\rm e}_{4\mu} u_\nu + \mathfrak V^{\rm e}_{4\nu} u_\mu)$  \\  \hline
$d=2$ &  $T^{\rm EM}_{c.t.\, \mu\nu} = E_\mu E_\nu - \frac12 E_\rho^2 (P_{\mu\nu} + u_\mu u_\nu)$  \\
\hline
\end{tabular}
\caption{\label{tab: counter term EM field} The counter term of the external electromagnetic field in different dimensions. }
\end{table}

With the second order derivative expansions of the global on-shell metric \cref{eq: global on-shell metric rAdS} and the vector probe \cref{eq: Amu 2nd order expansion} plugged into \cref{eq: definition of stress tensor}, we obtain the second order stress tensor of the relativistic fluid on the boundary
\begin{align}\label{eq: stress-energy tensor rAdS}
T_{\mu\nu} =&\; \varepsilon u_\mu u_\nu + \mathfrak p P_{\mu\nu} - (\eta \cdot 2\sigma_{\mu\nu} + \zeta P_{\mu\nu} \partial u) + \eta \tau_\pi \cdot 2\left( \sideset{_\langle}{}{\mathop D}\sigma_{\mu\nu\rangle} + \frac1{p-q} \sigma_{\mu\nu} \partial u \right) \cr
&+ \eta \tau_\pi^* \frac{2\sigma_{\mu\nu} \partial u}{p-q} + \lambda_1 \cdot 4\sigma_{\langle\mu}^{~~\rho}\sigma_{\nu\rangle\rho} + \lambda_2 \cdot 2 \sigma_{\langle\mu}^{~~\rho} \Omega_{\nu\rangle\rho} + \lambda_E E_{\langle\mu} E_{\nu\rangle} + \lambda_B \left( - \tilde B_{\langle\mu}^{~~\rho} \tilde B_{\nu\rangle\rho} \right) \cr
&+ P_{\mu\nu} \left[ \zeta \tau_\Pi D(\partial u) + \xi_1 \cdot 4 \sigma_{\alpha\beta}^2 + \xi_2 (\partial u)^2 + \xi_E E_\rho^2 + \xi_B \left( - \frac12 \tilde B_{\rho\sigma}^2 \right) \right].
\end{align}
The thermodynamic quantities, the first order transport coefficients $\eta$, $\zeta$ and the second order dynamical transport coefficients $\eta \tau_\pi$, $\eta \tau_\pi^*$, $\lambda_{1,2}$, $\zeta \tau_\Pi$ and $\xi_{1,2}$ have been derived in \cite{Wu2111}, which will not be presented here again. The new results are $\lambda_{E,B}$ and $\xi_{E,B}$ which are connected with the external electromagnetic field. The general forms of $\lambda_{E,B}$ for $p>3$ are
\begin{align}\label{eq: lambda EB}
\lambda_E &= \frac{1}{2\kappa_{p-q+2}^2} \left[ - \frac{p-7}{4(p-3)} - \frac1{p+1} \left( H_{-\frac2{p+1}} - H_{\frac4{p+1}} \right) \right] \frac{r_H^{p-1}}{L^{p-2}}, \qquad \lambda_B = \frac{1}{2\kappa_{p-q+2}^2} \frac1{p-3} \frac{r_H^{p-1}}{L^{p-2}},
\end{align}
and the explicit form for $p=3$ are listed together with the special cases $p=4$, 5 in \cref{tab: list of lambda EB}.
\begin{table}[]\renewcommand{\arraystretch}{1.58}
\centering
\begin{tabular}{|c|c|c|c|c|}
  \hline
  Coefficients & $p=5$ & $p=4$ & $p=3$ & Viscous Terms \\ \hline
  $\lambda_E$ & $\frac12$ & $1 + \frac{\pi}5 \sqrt{\frac12 - \frac1{2\sqrt5}} - \frac{\operatorname{arcoth}\sqrt5}{\sqrt5}$ & $\frac{\ln 2}2$ & $E_{\langle\mu} E_{\nu\rangle}$ \\ \hline
  $\lambda_B$ & $\frac12$ & 1 & Not exists & $- \tilde B_{\langle\mu}^{~~\rho} \tilde B_{\nu\rangle\rho}$ \\
  \hline
\end{tabular}
\caption{\label{tab: list of lambda EB} The explicit lists of $\lambda_E$ and $\lambda_B$.}
\end{table}

The general forms of $\xi_{E,B}$ for the situations of $p>3$ are
\begin{align}\label{eq: xi EB}
\xi_E &= \frac{1}{2 \kappa_{p-q+2}^2} \left[ - \frac{q(p-7)}{4p(p-q)(p-3)} - \frac{q}{p(p-q)(p+1)} \left( H_{-\frac2{p+1}} - H_{\frac4{p+1}} \right) \right] \frac{r_H^{p-1}}{L^{p-2}}, \cr
\xi_B &= \frac{1}{2 \kappa_{p-q+2}^2} \frac{2q}{p(p-q)(p-3)} \frac{r_H^{p-1}}{L^{p-2}}.
\end{align}
Their explicit results for $p=3$ are shown in \cref{tab: list of xi EB} together with $p=4$, 5.
\begin{table}[]\renewcommand{\arraystretch}{1.38}
\centering
\begin{tabular}{|c|c|c|c|c|}
  \hline
                 &            & $q=1$ & $\frac1{40}$ &  \\ \cline{3-4}
                 & \raisebox{-1.6ex}{$p=5$} & $q=2$  & $\frac1{15}$ &  \\ \cline{3-4}
                 &            & $q=3$ & $\frac3{20}$ &  \\ \cline{3-4}
                 &            & $q=4$  & $\frac2{5}$ &  \\ \cline{2-4}
    $\xi_E$  &            & $q=1$ & $\frac1{12} + \frac{\pi}{60} \sqrt{\frac12 - \frac1{2\sqrt5}} - \frac{\operatorname{arcoth}\sqrt5}{12\sqrt5}$ & $P_{\mu\nu} E_\rho^2$ \\ \cline{3-4}
                  & $p=4$ & $q=2$ & $\frac14 + \frac{\pi}{20} \sqrt{\frac12 - \frac1{2\sqrt5}} - \frac{\operatorname{arcoth}\sqrt5}{4\sqrt5}$ &  \\ \cline{3-4}
                  &            & $q=3$ & $\frac34 + \frac{3\pi}{20} \sqrt{\frac12 - \frac1{2\sqrt5}} - \frac{3\operatorname{arcoth}\sqrt5}{4\sqrt5}$ &  \\ \cline{2-4}
                  & \raisebox{-1.6ex}{$p=3$} & $q=1$ & $\frac16 + \frac{\ln2}{12} $ &  \\ \cline{3-4}
                  &            & $q=2$ & $\frac16 + \frac{\ln2}3 $         &  \\
  \hline
                 &            & $q=1$ & $\frac1{20}$ &  \\ \cline{3-4}
                 & $p=5$ & $q=2$  & $\frac2{15}$ &  \\ \cline{3-4}
                 &            & $q=3$ & $\frac3{10}$ &  \\ \cline{2-4}
  \raisebox{1.3ex}{$\xi_B$}  & \raisebox{-1.3ex}{$p=4$} & $q=1$ & $\frac16$ & \raisebox{1.3ex}{$P_{\mu\nu} \left( - \frac12 \tilde B_{\rho\sigma}^2 \right)$} \\ \cline{3-4}
                  &            & $q=2$ & $\frac12$ &  \\ \cline{2-4}
                  & $p=3$ & $q=1$ & $\frac16$ &  \\
  \hline
\end{tabular}
\caption{\label{tab: list of xi EB} The explicit lists of $\xi_E$ and $\xi_B$. }
\end{table}
From the analytical forms of $\lambda_{E,B}$ and $\xi_{E,B}$ with $p>3$, it is easy to see the identities that they satisfy:
\begin{align}
\xi_E = \frac{q}{p(p-q)} \lambda_E = \frac{\gamma^2}2 \lambda_E, \qquad \xi_B = \frac{2q}{p(p-q)} \lambda_B = \gamma^2 \lambda_B.
\end{align}
These identities are the same as the external scalar field in \cite{Wu2412}. Note that the above identities are not valid when $p=3$.

$\xi_{E,B}$ are the two coefficients that previous works have never covered, since these two arising from the non-conformality of the bulk gravity.

At the end of this subsection, we would like to point out that although the results in \cref{tab: list of lambda EB,tab: list of xi EB} are only shown for the cases of $3\leq p\leq 5$, the analytical forms of \cref{eq: lambda EB,eq: xi EB} are actually valid for all $p\geq 4$ and $1\leq q\leq p-1$.

\subsection{The electric current}

Similarly as \cref{eq: definition of Jmu}, the second order electric current should be calculated via
\begin{align}
J_\mu^{(2)} = \frac1{2\kappa_{p-q+2}^2} \lim_{r \to \infty} \frac{(p-1)r^{p-1}}{L^{p-1}} \left[ A_\mu^{(2)} + { \left( \ln \frac{r}{L} \right)^{\delta_{p3}} \over 2(p-3)^{1-\delta_{p3}} } \left( \frac rL \right)^{-2} J_\mu^{\rm c.t.} \right].
\end{align}
Here $A_\mu^{(2)}$ is the vector probe with all solved second order perturbations and $J_\mu^{\rm c.t.}$ is the counter term of the external electromagnetic field at the second order, which can be presented as
\begin{align}
J_\mu^{\rm c.t.} =&\; (p-4) P_\mu^\nu DE_\nu + \frac{(-1)^{d-3}}{(d-3)!} \epsilon_{\mu\nu\rho\sigma_1\cdots\sigma_{d-3}} u^\rho \partial_{\bot}^\nu B^{\sigma_1\cdots\sigma_{d-3}} + (p-4) \Omega_{\mu\nu} E^\nu \cr
&+ (p-2) \sigma_{\mu\nu} E^\nu - \frac{d-p+1}{d-1} E_\mu \partial u - (p-4) (-1)^{d-3} \tilde B_{\mu\nu} Du^\nu.
\end{align}
Then one can extract the electric current of the relativistic fluid on the boundary as follows
\begin{align}
J_\mu =&\; \sigma_E E_\mu + \eta\tau_E P_\mu^\nu DE_\nu + \omega_B \frac{(-1)^{d-3}}{(d-3)!} \epsilon_{\mu\nu\rho\sigma_1\cdots\sigma_{d-3}} u^\rho \partial_{\bot}^\nu B^{\sigma_1\cdots\sigma_{d-3}} + \chi_1 \Omega_{\mu\nu} E^\nu \cr
&+ \chi_2 \sigma_{\mu\nu} E^\nu + \chi_3 E_\mu \partial u + \chi_5 (-1)^{d-3} \tilde B_{\mu\nu} Du^\nu.
\end{align}
Here we also record the first order result. There are six transport coefficients in the second order formulation of the electric current given above. When $p\neq 3$, they can be presented as
\begin{align}\label{eq: results of 2nd coefficients in Jmu}
\eta\tau_E &= \frac1{2\kappa_{p-q+2}^2} \left[ \frac{p-7}{4(p-3)} + \frac{H_{-\frac2{p+1}} - H_{\frac4{p+1}}}{p+1} \right] \frac{r_H^{p-3}}{L^{p-5}}, \qquad \omega_B = \frac1{2\kappa_{p-q+2}^2} \frac1{p-3} \frac{r_H^{p-3}}{L^{p-5}}, \cr
\chi_1 &= \frac1{2\kappa_{p-q+2}^2} \left[ \frac{p-7}{4(p-3)} + \frac{H_{-\frac2{p+1}} - H_{\frac4{p+1}}}{p+1} \right] \frac{r_H^{p-3}}{L^{p-5}}, \cr
\chi_2 &= \frac1{2\kappa_{p-q+2}^2} \left[ \frac{7-p}{4(p-3)} + \frac{H_{-\frac2{p+1}} + H_{\frac4{p+1}}}{p+1} \right] \frac{r_H^{p-3}}{L^{p-5}}, \cr
\chi_3 &= \frac1{2\kappa_{p-q+2}^2} \left[ \frac{(2p-3q)(p-7)}{4p(p-q)(p-3)} + \frac{(2p-q) H_{-\frac2{p+1}} - (2p-3q) H_{\frac4{p+1}}}{p(p+1)(p-q)} \right] \frac{r_H^{p-3}}{L^{p-5}}, \cr
\chi_5 &= \frac1{2\kappa_{p-q+2}^2} \frac{4-p}{p-3} \frac{r_H^{p-3}}{L^{p-5}},
\end{align}
The explicit results for $p=3$ are listed together with the situations of $p=4$, 5 in \cref{tab: list of chi3,tab: list of tauE omegaB chi125}.
\begin{table}[]\renewcommand{\arraystretch}{1.68}
\centering
\begin{tabular}{|c|c|c|c|>{\centering\arraybackslash}p{5.5cm}|}
  \hline
  Coefficients & $p=5$ & $p=4$ & $p=3$ & Viscous Terms \\ \hline
  $\eta\tau_E$ & $-\frac12$ & $-1 - \frac{\pi}5 \sqrt{\frac12 - \frac1{2\sqrt5}} + \frac{\operatorname{arcoth}\sqrt5}{\sqrt5}$ & $-\frac12 - \frac{\ln 2}2$ & $P_\mu^\nu DE_\nu$ \\ \hline
  $\omega_B$ & $\frac12$ & 1 & $\frac12$ & $\begin{aligned} &\textstyle \frac{(-1)^{d-3}}{(d-3)!} \epsilon_{\mu\nu\rho\sigma_1\cdots\sigma_{d-3}} u^\rho \partial_{\bot}^\nu B^{\sigma_1\cdots\sigma_{d-3}} \\
  &\textstyle - \Omega_{\mu\nu} E^\nu + \sigma_{\mu\nu} E^\nu - \frac{d-2}{d-1} E_\mu \partial u \end{aligned}$ \\ \hline
  $\chi_1$ & $-\frac12$ & $-1 - \frac{\pi}5 \sqrt{\frac12 - \frac1{2\sqrt5}} + \frac{\operatorname{arcoth}\sqrt5}{\sqrt5}$ & $-\frac32 - \frac{\ln 2}2$ & $\Omega_{\mu\nu} E^\nu$ \\ \hline
  $\chi_2$ & $\frac12 + \frac{\pi}{6\sqrt3} - \frac{\ln 3}2$ & $1 + \frac{\pi}5 \sqrt{\frac12 + \frac1{2\sqrt5}} - \frac{\ln 5}2$ & $-\frac12 - \frac{\ln 2}2$ & $\sigma_{\mu\nu} E^\nu$ \\ \hline
  $\chi_5$ & $-\frac12$ & 0 & $1+\frac34 \ln 2$ & $(-1)^{d-3} \tilde B_{\mu\nu} Du^\nu$ \\
  \hline
\end{tabular}
\caption{\label{tab: list of tauE omegaB chi125} The explicit lists of $\eta\tau_E$, $\omega_B$ and $\chi_{1,2,5}$. These five transport coefficients are only valid for $p\geq 3$.}
\end{table}

The results of $\lambda_E$ and $\xi_E$, together with $\eta \tau_E$ and $\chi_{1,2,3}$ in the above reveal a completely new
analytical structure of $a+b H_1+c H_2$, where $H_{1,2}$ are the harmonic numbers and $a$, $b$ and $c$ are constants related to $p$, $q$. Our previous works show that either the results of dynamical second order transport coefficients \cite{Wu1604,Wu1807,Wu2012,Wu2111,Wu2307} or the second order transport coefficients of the external scalar field \cite{Wu2412} have the analytical structure of $a+b H$, with $H$ the harmonic number. While the coefficients associated with the external electromagnetic field contains two harmonic numbers. The reason lies in the fact that the solution of $F_a$ \cref{eq: Fa solution} has two hypergeometric functions, which relate to the harmonic numbers.

\begin{table}[]\renewcommand{\arraystretch}{1.68}
\centering
\begin{tabular}{|c|c|c|c|c|}
  \hline
                 &            & $q=1$ & $- \frac{7}{40} + \frac{\pi}{120\sqrt3} - \frac{\ln3}{40}$ &  \\ \cline{3-4}
                 & \raisebox{-1.6ex}{$p=5$} & $q=2$  & $- \frac2{15} + \frac{\pi}{45\sqrt3} - \frac{\ln3}{15}$ &  \\ \cline{3-4}
                 &            & $q=3$ & $- \frac1{20} + \frac{\pi}{20\sqrt3} - \frac{3\ln3}{20}$ &  \\ \cline{3-4}
                 &            & $q=4$  & $\frac1{5} + \frac{2\pi}{15\sqrt3} - \frac{2\ln3}{5}$ &  \\ \cline{2-4}
  \raisebox{-1.6ex}{$\chi_3$}  &            & $q=1$ & $-\frac5{12} - \frac{\pi}{60} \sqrt{\frac{37}2 - \frac{59}{2\sqrt5}} + \frac{\operatorname{arcoth}\sqrt5}{2\sqrt5} - \frac{\ln5}{24}$ & \raisebox{-1.6ex}{$E_\mu \partial u$} \\ \cline{3-4}
                  & $p=4$ & $q=2$ & $-\frac14 - \frac{\pi}{20} \sqrt{\frac52 - \frac{11}{2\sqrt5}} + \frac{\operatorname{arcoth}\sqrt5}{2\sqrt5} - \frac{\ln5}{8}$ &  \\ \cline{3-4}
                  &            & $q=3$ & $\frac14 + \frac{\pi}{20} \sqrt{\frac{13}2 - \frac{19}{2\sqrt5}} + \frac{\operatorname{arcoth}\sqrt5}{2\sqrt5} - \frac{3\ln5}{8}$ &  \\ \cline{2-4}
                  & \raisebox{-1.6ex}{$p=3$} & $q=1$ & $-\frac5{12} - \frac5{12} \ln2$ &  \\ \cline{3-4}
                  &            & $q=2$ & $-\frac23 - \frac23 \ln2$         &  \\ \cline{2-4}
                  & $p=2$ & $q=1$ & $- \frac{\pi}{6\sqrt3} - \frac{\ln3}2$ &  \\
  \hline
\end{tabular}
\caption{\label{tab: list of chi3} The explicit lists of $\chi_3$. }
\end{table}
From the results of the coefficients of $J_\mu$, only $\chi_3$ depends on $q$, the other five are $q$-independent. From the experience of the research on the dynamical coefficients in \cite{Wu2111}, the coefficients that have $q$-dependence are non-conformal. This makes us infer that $\eta \tau_E$, $\omega_B$ and $\chi_{1,2,5}$ are all conformal coefficients. The study on 4D charged conformal relativistic fluid \cite{Megias1304} does find $\eta \tau_E$, $\omega_B$ and $\chi_{1,2}$, but not $\chi_5$.
It is interesting to note that in the list of all the second order vector viscous terms in \cite{Megias1304}, there is no term like $\epsilon_{\mu\nu\rho\sigma} u^\nu Du^\rho B^\sigma$. Maybe this term is overlooked in this paper.

So, $\chi_3$ and $\chi_5$ are the new discoveries that previous studies do not cover. $\chi_3$ is the coefficient of the viscous term $E_\mu \partial u$, which characterize the interaction between electric field and the volume expansion of the fluid, while $\chi_5$ has connections with the vector product of the acceleration of the fluid and the magnetic field.

The analytical forms of the second order transport coefficients in the electric currents \cref{eq: results of 2nd coefficients in Jmu} show that they satisfy the following three identities
\begin{align}
\chi_1 = \eta\tau_E, \qquad \chi_3 = 2c_s^2 \eta\tau_E + \left( \frac1{p-q} - c_s^2 \right) \chi_2, \qquad \chi_5 = (4-p) \omega_B.
\end{align}
With $c_s^2=\frac1{p}$ the sound speed of the relativistic fluid corresponding to the reduced AdS black hole \cite{Wu2111}. So the independent coefficients in the electric current can be chosen as $\eta\tau_E$, $\omega_B$ and $\chi_2$. We can also find the following relations between the stress tensor coefficients and those of the electric current if ignoring the dimensions of them:
\begin{align}
\eta\tau_E = - \lambda_E, \qquad \omega_B = \lambda_B.
\end{align}

\section{Summary and Outlook}

Using the fluid/gravity correspondence, we study the second order transport properties for a neutral non-conformal relativistic fluid exposed to an external electromagnetic field. The bulk geometry is the dimensionally reduced AdS black hole with a probe vector field that does not backreact on the geometry. We obtain four new second order coefficients in the stress tensor compared with those of \cite{Wu2111}: $\lambda_{E,B}$ and $\xi_{E,B}$, and six new ones in the electric current: $\eta \tau_E$, $\omega_B$ and $\chi_{1,2,3,5}$. Among these ten new coefficients, $\xi_{E,B}$ and $\chi_{3,5}$ have not, to our knowledge, been covered in previous studies on the similar subject. The analytical expressions for these external-field-related coefficients exhibit a completely novel structure.

Besides the reduced AdS black hole, the Chamblin-Reall gravities with a single background scalar field also have the reduced Dp-brane \cite{Wu1807}, the reduced compactified Dp-brane \cite{Wu1508,Wu1604,Wu2012} and the reduced smeared Dp-brane \cite{Wu2307}. The calculations in \cite{Wu2012,Wu2307} have shown that the seven dynamical second order transport coefficients of the compactified and smeared Dp-brane are connected because these two backgrounds are T-dual to each other. It is therefore interesting to examine whether the transport coefficients involving the external electromagnetic field exhibit the same relation.

The second direction to investigate is to consider corrections from a mixed gauge-gravitational Chern-Simons term as in \cite{Megias1304}. The results of \cite{Megias1304} suggest that $\lambda_B$ and $\xi_B$ from the stress tensor, as well as $\omega_B$ and $\chi_1$ from the electric current, may receive corrections from this gauge-gravitational Chern-Simons term.
Another promising direction is to find the transport coefficients of the mixed terms of an external scalar and an electromagnetic field. Such terms should all be second order, examples include mixed tensors such as $E_{\langle \mu} \partial^{\bot}_{\nu\rangle}\phi$ and $\tilde B_{\mu\nu} D\phi$, and mixed vectors like $E_\mu D\phi$ and $\tilde B_{\mu\nu} \partial^\nu_{\bot}\phi$.

In this work, the bulk vector field is treated in the probe limit such that it does not backreact on the background geometry. If the bulk vector field has backreaction on the background, the dual boundary theory is a relativistic magnetofluid \cite{Grozdanov1707,Wang2408}. We hope this work may help stimulate further investigations of magnetohydrodynamics.

\makeatletter
\newcommand{\toclesssection}[1]{%
  \begingroup
  \let\addcontentsline\@gobblethree 
  \section{#1}%
  \endgroup
}
\makeatother
\toclesssection{Acknowledgement}

This work is supported by the Young Scientists Fund of the National Natural Science Foundation of China (Grant No. 11805002).

\vspace{3ex}

\appendix

\section{The viscous terms in various dimensions}

In the appendix, we list explicitly all the spatial components of all type of viscous terms for dimensions $d=2$, 3 and 4.
\begin{table}[H]\renewcommand{\arraystretch}{1.28}
\centering
\begin{tabular}{|l|l|l|}
  \hline
  Scalars of $\mathrm{SO}(1)$ & Vectors of $\mathrm{SO}(1)$  \\
  \hline\hline
  $\mathbf{s}_1 = \frac1{r_H} \partial_0^2 r_H$           & $\mathbf{v}_{1} = \frac1{r_H} \partial_0\partial_1 r_H$  \\
  $\mathbf{s}_2 = \partial_0\partial_1\beta_1$               & $\mathbf{v}_{2} = \partial_0^2\beta_1$  \\
  $\mathbf{s}_3 = \frac1{r_H} \partial_1^2 r_H$           & $\mathbf{v}_3 = \partial_1^2\beta_1$  \\
  $\mathfrak S_1 = \partial_0\beta_1\partial_0\beta_1$  & $\mathfrak V_{1} = \partial_0\beta_1\partial_1\beta_1$  \\
  $\mathfrak S_3 = (\partial_1\beta_1)^2$                      &                                                                                        \\  \hline
  $\mathbf{s}^{\rm e} = \partial_i E_i$                          &  $\mathbf{v}^{\rm e}_{1i} = \partial_0 E_i$   \\
  $\mathfrak S^{\rm e}_1 = E_i^2$                                &  $\mathfrak V^{\rm e}_{3i} = E_i \partial \beta$    \\
  $\mathfrak S^{\rm e}_2 = E_i \partial_0 \beta_i$        &                                                                         \\
  \hline
\end{tabular}
\caption{\label{tab: D1 2nd order viscous terms list} The spatial components of all viscous terms in $d=2$.}
\end{table}

\begin{table}[H]\renewcommand{\arraystretch}{1.28}
\centering
\begin{tabular}{|l|l|l|}
  \hline
  Scalars of $\mathrm{SO}(2)$                           &         Vectors of $\mathrm{SO}(2)$             &\quad  Tensors of $\mathrm{SO}(2)$ \\ \hline\hline
 $\mathbf{s}_1=\frac1{r_H}\partial_0^2r_H$      & $\mathbf{v}_{1i} = \frac1{r_H} \partial_0\partial_i r_H$ & $\mathbf{t}_{1ij} = \frac1{r_H} \partial_i\partial_j r_H - \frac1{2} \delta_{ij} \mathbf{s}_3$ \\
  $\mathbf{s}_2 = \partial_0\partial_i\beta_i$           & $\mathbf{v}_{2i} = \partial_0^2\beta_i$       & $\mathbf{t}_{2ij} = \partial_0 \Omega_{ij}$ \\
  $\mathbf{s}_3 = \frac1{r_H}\partial_i^2r_H$        & $\mathbf{v}_{3i} = \partial_j^2\beta_i$        & $\mathbf{t}_{3ij} = \partial_0\sigma_{ij}$ \\
  $\mathfrak S_1 = \partial_0\beta_i\partial_0\beta_i$ & $\mathbf{v}_{4i}=\partial_j\Omega_{ij}$      & $\mathfrak T_{1ij} = \partial_0\beta_i\partial_0\beta_j - \frac1{2} \delta_{ij} \mathfrak S_1$ \\
  $\mathfrak S_3 = (\partial_i\beta_i)^2$  & $\mathbf{v}_{5i} = \partial_j\sigma_{ij}$  & $\mathfrak T_{3ij} = \Omega_{ij} \partial \beta$  \\
  $\mathfrak S_4 = \Omega_{ij} \Omega_{ij}$                    & $\mathfrak V_{1i} = \partial_0\beta_i\partial\beta$     & $\mathfrak T_{4ij}=\sigma_{ij}\partial\beta$  \\
  $\mathfrak S_5=\sigma_{ij}\sigma_{ij}$          &  $\mathfrak V_{2i} = \partial_0\beta_j \Omega_{ij}$  & $\mathfrak T_{7ij} = \sigma_{(i}^{~~k} \Omega_{j)k}$  \\
                                                                           & $\mathfrak V_{3i} = \partial_0\beta_j \sigma_{ij}$  &   \\    \hline
  $\mathbf{s}^{\rm e} = \partial_i E_i$       &  $\mathbf{v}^{\rm e}_{1i} = \partial_0 E_i$  & $\mathfrak T^E_{ij} = E_i E_j - \frac{1}{2} \delta_{ij} E_k^2$  \\
  $\mathfrak S^{\rm e}_1 = E_i^2$       &  $\mathbf{v}^{\rm e}_{2i} = \partial_j F_{ij} = \epsilon_{ij} \partial_j B$  &  \\
  $\mathfrak S^{\rm e}_2 = E_i \partial_0 \beta_i$  & $\mathfrak V^{\rm e}_{1i} = \Omega_{ij} E_j$ &                 \\
  $\mathfrak S^{\rm e}_3 = B^2$          &  $\mathfrak V^{\rm e}_{2i} = \sigma_{ij} E_j$  & \\
  $\mathfrak S^{\rm e}_4 = \epsilon_{ij} \Omega_{ij} B$          & $\mathfrak V^{\rm e}_{3i} = E_i \partial \beta$  &               \\
                                                                                 &  $\mathfrak V^{\rm e}_{4i} = \epsilon_{ij} E_j B$  &          \\
                                                                                 &  $\mathfrak V^{\rm e}_{5i} = \epsilon_{ij} \partial_0 \beta_j B$  &          \\ \hline
\end{tabular}
\caption{\label{tab: 2nd order spatial viscous terms} The spatial components of all viscous terms in $d=3$.}
\end{table}

\begin{table}[H]\renewcommand{\arraystretch}{1.28}
\centering
\begin{tabular}{|l|l|l|}
  \hline
  Scalars of $\mathrm{SO}(3)$                                 &                 Vectors of $\mathrm{SO}(3)$                      &\quad  Tensors of $\mathrm{SO}(3)$ \\ \hline\hline
 $\mathbf{s}_1=\frac1{r_H}\partial_0^2r_H$          & $\mathbf{v}_{1i} = \frac1{r_H} \partial_0\partial_i r_H$ & $\mathbf{t}_{1ij} = \frac1{r_H} \partial_i\partial_j r_H - \frac1{3} \delta_{ij} \mathbf{s}_3$ \\
  $\mathbf{s}_2 = \partial_0\partial_i\beta_i$           & $\mathbf{v}_{2i} = \partial_0^2\beta_i$       & $\mathbf{t}_{2ij} = \partial_0 \Omega_{ij}$ \\
  $\mathbf{s}_3 = \frac1{r_H}\partial_i^2r_H$        & $\mathbf{v}_{3i} = \partial_j^2\beta_i$        & $\mathbf{t}_{3ij} = \partial_0\sigma_{ij}$ \\
  $\mathfrak S_1 = \partial_0\beta_i\partial_0\beta_i$ & $\mathbf{v}_{4i}=\partial_j\Omega_{ij}$      & $\mathfrak T_{1ij} = \partial_0\beta_i\partial_0\beta_j - \frac1{3} \delta_{ij} \mathfrak S_1$ \\
  $\mathfrak S_2 = \epsilon_{ijk} \partial_0 \beta_i \partial_j \beta_k$  & $\mathbf{v}_{5i} = \partial_j\sigma_{ij}$  & $\mathfrak T_{2ij} = \sigma_{[i}^{~~k} \Omega_{j]k}$ \\
  $\mathfrak S_3 = (\partial_i\beta_i)^2$                    & $\mathfrak V_{1i} = \partial_0\beta_i\partial\beta$     & $\mathfrak T_{3ij} = \Omega_{ij} \partial \beta$ \\
  $\mathfrak S_4 = \Omega_{ij} \Omega_{ij}$          &  $\mathfrak V_{2i} = \partial_0\beta_j \Omega_{ij}$  & $\mathfrak T_{4ij}=\sigma_{ij}\partial\beta$ \\
  $\mathfrak S_5=\sigma_{ij}\sigma_{ij}$                  & $\mathfrak V_{3i} = \partial_0\beta_j \sigma_{ij}$  & $\mathfrak T_{5ij} = \Omega_i^{~k}\Omega_{jk} - \frac1{3} \delta_{ij} \mathfrak S_4$ \\   \cline{1-2}
  $\mathbf{s}^{\rm e} = \partial_i E_i$       &  $\mathbf{v}^{\rm e}_{1i} = \partial_0 E_i$  &  $\mathfrak T_{6ij} = \sigma_i^{~k}\sigma_{jk} - \frac1{3} \delta_{ij} \mathfrak S_5$ \\
  $\mathfrak S^{\rm e}_1 = E_i^2$             &  $\mathbf{v}^{\rm e}_{2i} = \partial_j F_{ij} = - \epsilon_{ijk} \partial_j B_k$  & $\mathfrak T_{7ij} = \sigma_{(i}^{~~k} \Omega_{j)k}$ \\   \cline{3-3}
  $\mathfrak S^{\rm e}_2 = E_i \partial_0 \beta_i$  & $\mathfrak V^{\rm e}_{1i} = \Omega_{ij} E_j$ &  $\mathfrak T^E_{ij} = E_i E_j - \frac{1}{3} \delta_{ij} E_k^2$ \\
  $\mathfrak S^{\rm e}_3 = B_i^2$                          &  $\mathfrak V^{\rm e}_{2i} = \sigma_{ij} E_j$  & $\mathfrak T^B_{ij} = B_i B_j - \frac{1}{3} \delta_{ij} B_k^2$\\
  $\mathfrak S^{\rm e}_4 = - \epsilon_{ijk} B_i \Omega_{jk}$ & $\mathfrak V^{\rm e}_{3i} = E_i \partial \beta$  & \\
                                                                                                  &  $\mathfrak V^{\rm e}_{4i} = - \epsilon_{ijk} E_j B_k$  &          \\
                                                                                                  &  $\mathfrak V^{\rm e}_{5i} = - \epsilon_{ijk} \partial_0 \beta_j B_k$  &          \\ \hline
\end{tabular}
\caption{\label{tab: 2nd order spatial viscous terms} The spatial components of all viscous terms in $d=4$.}
\end{table}


\providecommand{\href}[2]{#2}\begingroup\raggedright\endgroup

\end{document}